\documentclass[11pt, a4paper]{article}

\usepackage[utf8]{inputenc}
\usepackage[T1]{fontenc}
\usepackage{lmodern}
\usepackage{microtype}

\usepackage[margin=1.95cm, top=1.95cm, bottom=1.95cm, headheight=22pt, headsep=9pt]{geometry}
\usepackage{setspace}
\usepackage[skip=4.5pt plus 1pt, indent=0pt]{parskip}
\usepackage{titlesec}
\usepackage{fancyhdr}
\usepackage{enumitem}

\usepackage{amsmath}
\usepackage{amssymb}

\usepackage{graphicx}
\usepackage{booktabs}
\usepackage{tabularx}
\usepackage{array}
\usepackage{float}
\usepackage[font=small, labelfont=bf, skip=6pt]{caption}
\usepackage{xcolor}
\usepackage{colortbl}
\usepackage{tcolorbox}

\usepackage{natbib}

\definecolor{navy}{HTML}{1B365D}
\definecolor{tealaccent}{HTML}{1F6F6D}
\definecolor{crimson}{HTML}{A61C1C}
\definecolor{boxbg}{HTML}{F4F7FA}
\definecolor{boxborder}{HTML}{1B365D}
\definecolor{barnetrow}{HTML}{FDF2F2}
\definecolor{slate}{HTML}{4A5568}

\titleformat{\section}
    {\normalfont\Large\bfseries\color{navy}\raggedright}
    {\thesection}{0.6em}{}
\titleformat{\subsection}
    {\normalfont\large\bfseries\color{navy}\raggedright}
    {\thesubsection}{0.5em}{}
\titleformat{\paragraph}[runin]
    {\normalfont\normalsize\bfseries\color{navy}}
    {}{0em}{}

\titlespacing*{\section}{0pt}{11pt plus 3pt minus 2pt}{4pt plus 1pt}
\titlespacing*{\subsection}{0pt}{8pt plus 2pt minus 1pt}{2pt plus 1pt}

\setlist[itemize]{leftmargin=1.4em, itemsep=2.5pt, topsep=3pt, parsep=0.5pt}
\setlist[enumerate]{leftmargin=1.6em, itemsep=3pt, topsep=3pt, parsep=0.5pt}

\renewcommand{\headrulewidth}{0.4pt}
\renewcommand{\headrule}{\hbox to\headwidth{\color{navy!25}\leaders\hrule height \headrulewidth\hfill}}

\fancypagestyle{plain}{
    \fancyhf{}
    \fancyfoot[C]{\footnotesize\color{slate}\thepage}
    \renewcommand{\headrulewidth}{0pt}
}

\usepackage{xurl}
\usepackage{hyperref}
\hypersetup{
    colorlinks=true,
    linkcolor=navy,
    citecolor=navy,
    urlcolor=navy,
    pdftitle={Value for Money or Fiscal Drift? An Econometric Efficiency Frontier and Forensic Spend Analysis of London Boroughs (Case Study: Barnet Council)},
    pdfauthor={Stylianos Kampakis, PhD, CStat},
    pdfsubject={Econometric Efficiency Benchmarking and Forensic Audit of London Boroughs},
    pdfkeywords={local government efficiency, Stochastic Frontier Analysis, Data Envelopment Analysis, Simar-Wilson bootstrap, municipal finance, Exceptional Financial Support, London boroughs, Barnet Council}
}

\graphicspath{{figures/}}
\begin{document}
\thispagestyle{plain}

% ======================================================================
% TITLE BLOCK
% ======================================================================
\begin{center}
    {\LARGE\bfseries\color{navy} Value for Money or Fiscal Drift?}\\[0.3em]
    {\large\bfseries\color{navy} Measuring Council Efficiency Across London and Auditing Barnet Council}\\[0.55em]
    {\normalsize\color{slate} Evidence from 256 Audited Borough-Years (2018--2026) and 954,773 Barnet Council Payments}\\[0.9em]
    {\normalsize\bfseries Stylianos Kampakis, PhD, CStat}\\[0.15em]
    {\small\color{slate} Chartered Statistician \textbar\ Founder, The Tesseract Academy \textbar\ \texttt{stylianos.kampakis@gmail.com}}\\[0.15em]
    {\small\color{slate}\textit{Working Paper, December 2026}}\footnote{Independent research based exclusively on official UK open government statistics and Barnet Council transparency releases. Direct source URLs and official table identifiers are listed in the References. Part~I presents all empirical findings in plain English; the Technical Appendix documents all econometric equations, statistical diagnostics, and full 32-borough reference tables.}
\end{center}

\vspace{0.3em}

% ======================================================================
% PLAIN-ENGLISH ABSTRACT (150-180 WORDS)
% ======================================================================
\begin{abstract}
\noindent Ten London boroughs required emergency government bailout loans totalling \pounds1.02 billion across 2025/26 and 2026/27. Using eight years of audited accounts across all 32 London boroughs and five objective service outcomes, this study measures municipal value for money and audits Barnet Council.

\vspace{0.4em}
\noindent Three findings stand out. First, Barnet ranks 31st of 32 London boroughs for efficiency (72.1\%), ahead only of Croydon, despite being London's largest borough with below-average deprivation. Relative to its eight closest outer-London peers, Barnet's annual spending gap runs from \pounds37m to \pounds75m, alongside weaker recycling (27.8\% vs 36.2\%) and Council Tax collection (92.8\% vs 95.0\%). Second, removing all social care and housing still leaves Barnet 29th of 32. Third, auditing 954,773 clean Barnet payments reveals \pounds240m/year flowing to council subsidiaries, \pounds88.5m over three years to Capita, a 76\% consultancy jump, and \pounds100k+ staff rising from 35 to 62 in 13 months.

\vspace{0.4em}
\noindent Higher Council Tax does not buy higher efficiency. Stabilising Barnet without perpetual emergency borrowing requires lowering unit costs in adult care, controllable overheads, agency and consultancy spend, and tax collection.

\end{abstract}

\vspace{0.4em}

% ======================================================================
% KEY FINDINGS AT A GLANCE BOX
% ======================================================================
\begin{tcolorbox}[
    colback=boxbg,
    colframe=boxborder,
    boxrule=0.8pt,
    arc=2pt,
    left=10pt,
    right=10pt,
    top=8pt,
    bottom=8pt,
    title={\textbf{Key Findings at a Glance}},
    coltitle=white,
    colbacktitle=navy,
    fonttitle=\normalsize
]
\small
\begin{itemize}[leftmargin=1.2em, itemsep=4pt, topsep=2pt]
    \item \textbf{31st of 32 for Value for Money:} Barnet achieves an overall efficiency score of \textbf{72.1\%} (ahead only of Croydon at 67.1\%), far behind its eight closest outer-London peers (\textbf{87.5\%} average). Even when all adult social care, children's social care, and housing spending are removed, Barnet still ranks \textbf{29th of 32}.
    \item \textbf{\pounds37m to \pounds75m Annual Spending Gap:} After adjusting for Barnet's 408,087 population, deprivation, homelessness caseloads, and service quality, its spending sits \textbf{\pounds37m to \pounds75m per year} above benchmarks (\pounds236 to \pounds481 per household). Adult Social Care (+\pounds21.0m vs peers) and Highways (+\pounds6.0m) lead the gap, while recycling (\textbf{27.8\%} vs 36.2\%) and Council Tax collection (\textbf{92.8\%} vs 95.0\%) lag peers.
    \item \textbf{Double Vulnerability Behind \pounds135.3m in Bailout Loans:} Several London councils receiving emergency loans (such as Haringey \#2 and Hillingdon \#7) operate efficiently but hit sudden reserves or housing shocks. Barnet is one of only two boroughs combining bottom-two efficiency (\#31) with top-three fiscal stress (\textbf{\#2 at 98.0/100}) after losing \textbf{69.8\%} of its real usable reserves in three years.
    \item \textbf{Controllable Outflows in 954,773 Clean Barnet Payments:} After stripping 11 unlabelled grand-total CSV rows (\pounds834.4m of false double-counting), Barnet's ledger shows \textbf{\pounds240.0m} paid to council subsidiaries in 2025/26, \textbf{\pounds88.5m} over three years to legacy Capita contracts, \textbf{\pounds69.1m} to agency staff, a \textbf{+76.4\%} jump in strict external consultancy to \pounds5.52m, and \textbf{\pounds100k+ senior officers rising from 35 to 62 (+77\%)} in 13 months.
\end{itemize}
\end{tcolorbox}

\clearpage

% ======================================================================
% SECTION 1: INTRODUCTION
% ======================================================================
\section{Introduction: Why Do Some London Councils Need Emergency Bailouts?}\label{sec:intro}

English local government finance has entered its sharpest period of strain since the modern borrowing system began. Across Greater London alone, ten of the 32 London boroughs received emergency government bailout loans (officially termed Exceptional Financial Support capitalisation directions) from the Ministry of Housing, Communities and Local Government (MHCLG) totalling \textbf{\pounds1,020.4 million} across 2025/26 and 2026/27 \citep{MHCLG_EFS2025,MHCLG_EFS2026}. These emergency approvals let councils fund everyday revenue deficits through long-term borrowing or asset sales, buying short-term cashflow relief at the cost of higher future debt repayments.

Public debate over why specific councils reach emergency bailouts remains stuck between two incomplete narratives. Councils often attribute their deficits entirely to forces outside their control, pointing to real-terms central grant reductions since 2010 and rising statutory demand in adult social care, children's placements, special educational needs (SEND), and temporary accommodation for homeless families. Critics, meanwhile, often single out individual pay packets or contracts without adjusting for a borough's population size, deprivation, or actual service quality.

Both stories fail a basic test of evidence. Without a fair benchmark linking \emph{multi-year spending} to \emph{local need} and \emph{measurable service outcomes}, residents, councillors, and national policymakers cannot tell a lean council hit by external shocks apart from a council experiencing persistent cost inefficiency and fiscal drift.

\subsection*{Why Barnet Council Is the Defining London Case Study}

The London Borough of Barnet sits squarely at the centre of this national question. With 408,087 residents in mid-2025, Barnet is London's most populous borough \citep{ONS_MYE2025}. It also sits in the less deprived half of the capital, with an Index of Multiple Deprivation score of 19.5 compared with 22.2 across London and 21.1 across outer London \citep{MHCLG_IoD2025}. Yet Barnet required \pounds55.7 million in emergency government bailout approvals for 2025/26 (drawing \pounds46.0 million in its final accounts) and a further \pounds79.6 million approval for 2026/27, bringing its two-year emergency package to \textbf{\pounds135.3 million} \citep{MHCLG_EFS2025,MHCLG_EFS2026}.

Following Barnet's second consecutive bailout request, MHCLG commissioned an External Assurance Review by the Chartered Institute of Public Finance and Accountancy (CIPFA), completed in May 2026 and published in August 2026 \citep{CIPFA_Barnet2026}. CIPFA documented projected budget deficits escalating from \pounds79.3 million in 2026/27 to \pounds113 million in 2027/28 and \pounds243.5 million by 2030/31 against less than \pounds20 million in identified recurring savings. It flagged thin unallocated reserves of \pounds15 million, over \pounds404 million in service investment loans to council subsidiaries (including \pounds296 million to Open Door Homes), and an internal audit finding that only 22\% of tested 2024/25 savings were backed by assured budget cuts. Most memorably, CIPFA captured Barnet's predicament in a single sentence: \emph{``The core issue is not widespread service failure, but that the council often pays a relatively high price to achieve broadly average outcomes''} \citep[p.~25]{CIPFA_Barnet2026}.

\begin{table}[htbp]
\centering
\caption{Snapshot: Barnet Council vs Its Eight Closest Outer-London Peers and All London Boroughs}
\label{tab:barnet_snapshot}
\footnotesize
\setlength{\tabcolsep}{5pt}
\begin{tabular}{@{}lrrr@{}}
\toprule
\textbf{Indicator (Latest Audited Official Release)} & \textbf{Barnet} & \textbf{8 Outer-London} & \textbf{All 32 London} \\
 & \textbf{Council} & \textbf{Peers Mean} & \textbf{Boroughs Mean} \\
\midrule
Resident Population (Mid-2025, ONS) & \textbf{408,087} (\#1) & 304,805 & 284,602 \\
Deprivation Score (IoD 2025; lower = less deprived) & \textbf{19.5} & 20.2 & 22.2 \\
\midrule
Composite Efficiency Score \& Rank (of 32) & \textbf{72.1\%} (\#31) & 87.5\% (avg \#12) & 83.9\% \\
Service Quality Index (5 outcomes; London mean = 50) & \textbf{44.5} (\#28) & 50.6 & 50.0 \\
Household Waste Recycling Rate (2024/25) & \textbf{27.8\%} & 36.2\% & 33.4\% \\
A-Roads in Good Condition (FYE 2026) & \textbf{90.0\%} & 92.8\% & 92.1\% \\
In-Year Council Tax Collection Rate (2025/26) & \textbf{92.8\%} & 95.0\% & 94.3\% \\
\midrule
Usable General Fund Reserves (\% of annual budget) & \textbf{19.9\%} & 40.0\% & 48.2\% \\
Council Debt Relative to Annual Budget & \textbf{4.41$\times$} & 3.08$\times$ & 3.70$\times$ \\
Emergency Bailout Loans Approved (2025/26--2026/27) & \textbf{\pounds135.3m} & \pounds49.4m (4 of 8) & \pounds31.9m (10 of 32) \\
Borough Band D Council Tax (2026/27, excl.\ GLA) & \textbf{\pounds1,622} & \pounds1,748 & \pounds1,603 \\
Senior Officers Paid \pounds100,000+ (Feb 2025 $\to$ Mar 2026) & \textbf{35 $\to$ 62 (+77\%)} & n/a & n/a \\
\bottomrule
\end{tabular}
\par\smallskip\raggedright\scriptsize
\emph{Notes:} Barnet's eight closest outer-London peers are its CIPFA Statistical Nearest Neighbours: Bromley, Harrow, Redbridge, Enfield, Havering, Hillingdon, Brent, and Merton. Reserves \% and Debt Ratio are measured relative to 2025/26 Net Revenue Expenditure from MHCLG official outturn accounts (\texttt{RS} and \texttt{COR\_C}). Senior officer headcount is compiled from Barnet Council's official Transparency Code releases (no single standardised cross-London table is published centrally).
\end{table}

Table~\ref{tab:barnet_snapshot} previews the core contrast that runs through this paper. Compared with its eight closest outer-London peers (defined by CIPFA's Statistical Nearest Neighbours group: Bromley, Harrow, Redbridge, Enfield, Havering, Hillingdon, Brent, and Merton), Barnet is roughly a third larger and slightly less deprived. Yet it ranks 31st of 32 boroughs for value for money, lags on recycling, road condition, and Council Tax collection, holds half the reserve buffer of its peers, carries heavier debt relative to its annual budget, and saw \pounds100,000+ senior staff jump by 77\% in 13 months.

\subsection*{What This Working Paper Does, and Our Editorial Neutrality}

This study puts CIPFA's qualitative diagnosis to a rigorous, London-wide quantitative test across all 32 London boroughs (excluding the City of London, whose 10,000-resident, 600,000-commuter structure is unique) and pairs macro-level efficiency benchmarks with a line-by-line audit of 954,773 Barnet Council payments. Part~I (Sections~\ref{sec:intro}--\ref{sec:policy}) presents the complete evidence in plain English for residents, councillors, journalists, and policymakers. The Technical Appendix (Appendices~A--E) preserves every mathematical equation, statistical diagnostic, and full 32-borough reference table for academic and technical scrutiny.

\paragraph{Strict Editorial and Legal Neutrality.}
Every finding in this paper is framed strictly in objective statistical, accounting, and audit language. We make no allegation or implication of fraud, corruption, misconduct, or illegality by Barnet Council, any other local authority, councillor, council officer, or supplier. No individual council officer is named anywhere in this report. Furthermore, Section~\ref{sec:barnet_gap} explicitly tests and gives full weight to the strongest counterarguments concerning unavoidable social care, homelessness, and historic tax-base pressures.

% ======================================================================
% SECTION 2: HOW WE MEASURED EFFICIENCY (PLAIN ENGLISH)
% ======================================================================
\section{How We Measured Efficiency (In Plain English)}\label{sec:how_measured}

Every number in this paper comes from 116 archived official UK government releases (MHCLG, HM Treasury, DfT, Defra, ONS, and Ofsted) and Barnet Council's Open Data Portal, retrieved in December 2026 \citep{MHCLG_RO2026,MHCLG_COR2026,BarnetOpenData2026}. Our main dataset covers all 32 London boroughs over eight audited financial years (2018/19 through 2025/26, or 256 borough-years in total), using the December 2026 accredited official outturn release. All pounds are converted into constant 2025/26 prices using HM Treasury's GDP deflators so inflation never distorts trends \citep{HMT_GDP2026}. Full file lists, official table codes, and econometric formulas appear in Appendices~A and~B.

\subsection*{Three Essential Accounting Clean-Ups}

Comparing raw council accounts directly is a classic trap. Before running any benchmark, we fixed three major accounting differences across London:
\begin{enumerate}
    \item \textbf{Removing Ring-Fenced Schools and Public Health Pass-Throughs:} Education (\pounds421.5m in Barnet in 2025/26) and Public Health (\pounds20.8m) are funded largely by ring-fenced national grants passed straight through to schools and health services. Our spending measure therefore focuses on core municipal services: adult social care, children's social care, housing and homelessness, highways, environment and waste, planning, culture, and central services.
    \item \textbf{Putting Waste Disposal on a Level Playing Field:} Twenty-two London boroughs (including Barnet, which paid \pounds18.70m to the North London Waste Authority in 2025/26) record waste disposal levies \emph{below} their main service expenditure lines. The remaining ten boroughs (such as Bromley, Croydon, and Westminster) include disposal directly inside environmental services. Leaving out disposal levies makes 22 boroughs appear \pounds35 to \pounds60 per resident cheaper than they really are. Adding those levies back restores exact apples-to-apples comparisons across all 32 boroughs.
    \item \textbf{Looking Past One-Off Internal Accounting Recharges:} Auditing Barnet's 2025/26 accounts revealed that its reported net Central Services spending dropped suddenly from \pounds42.4m (2023/24) and \pounds31.8m (2024/25) to just \pounds2.9m in 2025/26, even though gross Central Services spending remained \pounds67.3m. That sharp drop came from a \pounds23.0m single-year jump in internal income and recharges. Similarly, Barking and Dagenham reported negative net central services ($-\text{\pounds}26.7$m) in 2025/26. To stop one-off accounting swings from skewing results, we evaluate three-year smoothed averages (2023/24--2025/26), full eight-year panel trends, and gross spending alongside net spending.
\end{enumerate}

\subsection*{Holding Service Quality and Local Need Constant}

A council is not ``efficient'' if it spends less simply by letting roads crumble or missing Council Tax bills. We therefore pair spending with five strictly objective service outcomes that have zero missing data across all 32 London boroughs:
\begin{itemize}
    \item \textbf{A-Road Surface Quality:} Share of A-roads not needing urgent maintenance in 2026 (London average 92.1\%; Barnet 90.0\%) \citep{DfT_RDC2026}.
    \item \textbf{Household Waste Recycling:} Share of household waste recycled in 2024/25 (London average 33.4\%; outer-London average 37.3\%; Barnet 27.8\%) \citep{Defra_Waste2025}.
    \item \textbf{Planning Speed:} Share of major and non-major planning applications decided on time over the two years to September 2026 (London average 93.7\%; Barnet 93.7\%) \citep{MHCLG_COR2026}.
    \item \textbf{Council Tax Collection:} Share of Council Tax collected within the 2025/26 financial year (London average 94.3\%; outer-London average 95.2\%; Barnet 92.8\%) \citep{MHCLG_COR2026}.
    \item \textbf{Children's Services Inspection:} Ofsted overall effectiveness rating as at March 2026 (Barnet holds a ``Good'' rating, matching the outer-London peer average) \citep{Ofsted_ILACS2026}.
\end{itemize}

Combining all five measures on a 50-point scale yields our \textbf{Composite Service Quality Index}, where 50 is the London average. Bexley (61.0) and Bromley (60.5) lead London, Barnet's eight outer-London peers average 50.6, and Barnet scores 44.5 (28th of 32). Alongside service quality, our models hold constant each borough's deprivation score, share of older residents (65+), share of children (0--17), homelessness caseloads in temporary accommodation, urban density, and population size.

\subsection*{Why Population Size Matters, and How We Cross-Check Results}

One statistical finding changes how Barnet's budget must be read: \textbf{larger councils benefit strongly from economies of scale}. Fixed corporate overheads (executive leadership, finance, IT, legal, and commissioning) are spread over a wider resident base. Across London, doubling population size increases total municipal spending by well under double, materially lowering expected cost per resident. Because Barnet is London's largest borough at 408,087 residents (43\% above the London average of 284,602), a naive per-resident comparison that ignores scale makes Barnet look \pounds28 per resident \emph{cheaper} than average. Once population scale is properly accounted for, Barnet flips to \textbf{+\pounds91 per resident (+\pounds37.0m/year)} above need- and scale-adjusted expectations.

To ensure no ranking depends on a single statistical assumption, we triangulate three independent methods:
\begin{enumerate}
    \item \textbf{Eight-Year Cost Frontier (Panel Stochastic Frontier Analysis):} Estimates London's lowest achievable cost frontier across all 256 borough-years, separating persistent borough inefficiency from random year-to-year noise. Persistent borough-level differences explain 87\% of total cost variation, and efficiency gaps barely changed over the eight years.
    \item \textbf{Peer-Comparison Frontier (Bias-Corrected Data Envelopment Analysis):} Compares each borough directly against London's best-performing peers without assuming any fixed mathematical formula, using 2,000 statistical bootstrap resamples to correct small-sample bias.
    \item \textbf{Scale- and Need-Adjusted Regressions:} Cross-checks every borough using outlier-resistant and leave-one-out regressions so no borough is ever judged by a curve shaped by itself.
\end{enumerate}

Our headline \textbf{Composite Efficiency Index (0--100\%)} averages the first two frontiers equally. Crucially, to test whether statutory care or homelessness pressures unfairly penalise Barnet, we also rerun the entire analysis on \textbf{core local services only} (central overheads, waste and environment, highways, planning, and culture), excluding every pound of adult social care, children's social care, and housing. All mathematical details, diagnostic tests, and cross-method rank correlations (which show high convergence across methods) are documented in Appendices~B and~C.

% ======================================================================
% SECTION 3: LONDON EFFICIENCY LEAGUE TABLE
% ======================================================================
\section{London's Efficiency League Table: Barnet Ranks 31st of 32 Boroughs}\label{sec:league_table}

\begin{figure}[htbp]
    \centering
    \includegraphics[width=0.68\textwidth]{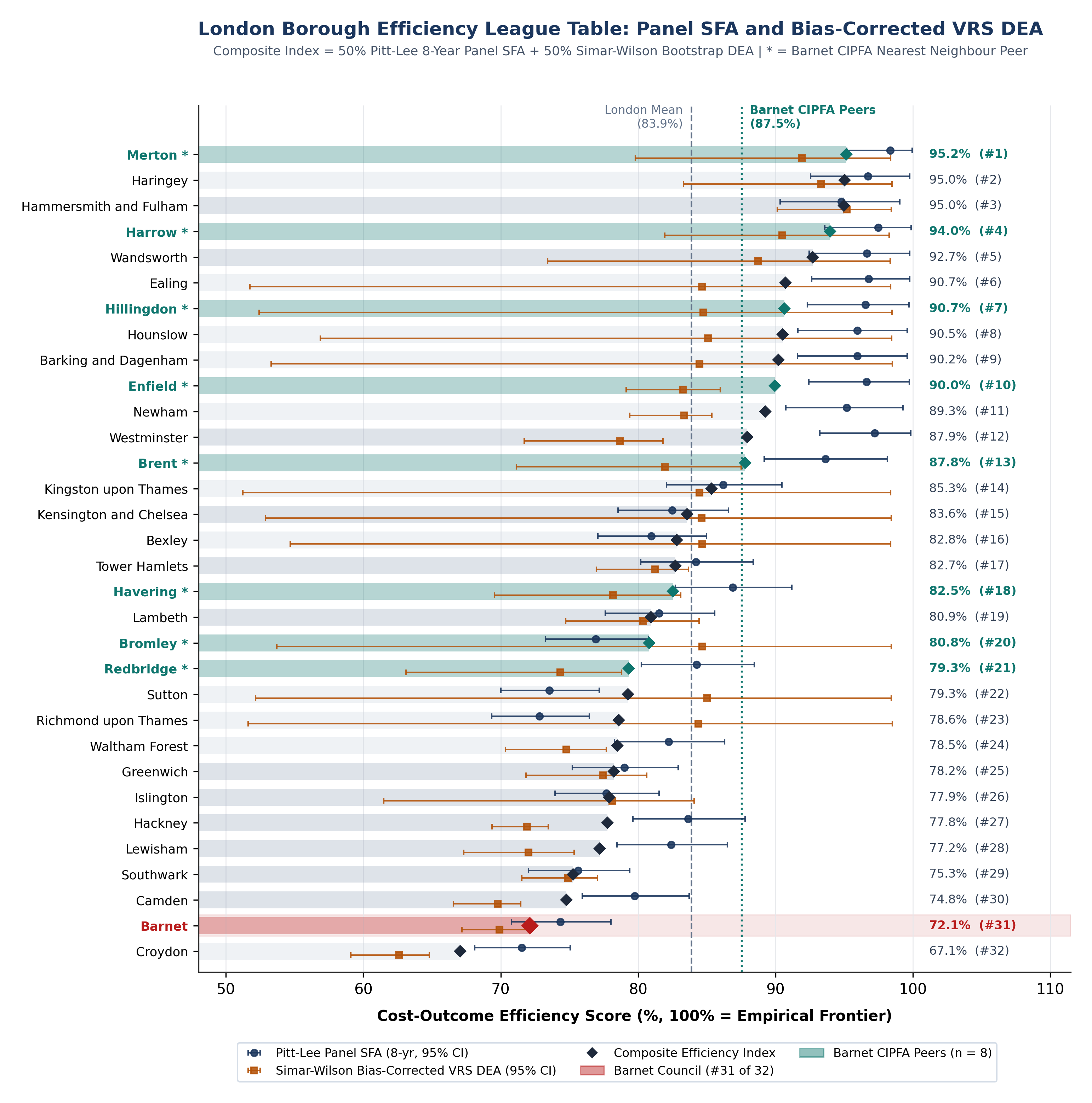}
    \caption{\textbf{Barnet ranks 31st of 32 London boroughs on value for money (72.1\%), well below its eight closest outer-London peers (87.5\% average).} Diamonds show the Composite Efficiency Index (averaging the eight-year cost frontier and the bias-corrected peer frontier), while navy circles and amber squares show each method separately with 95\% confidence intervals. Barnet is highlighted in crimson; its eight outer-London peers are shaded in teal with asterisks.}
    \label{fig:league_table}
\end{figure}

Figure~\ref{fig:league_table} maps every London borough on our Composite Efficiency Index alongside individual estimates and 95\% confidence intervals from both frontier methods. Across all 32 boroughs, average efficiency stands at \textbf{83.9\%}.

Table~\ref{tab:top_bottom} extracts the five most efficient and five least efficient London boroughs from the complete 32-borough league table (published in full in Appendix Table~\ref{tab:app_league_32}). The top tier proves that outer-London boroughs can deliver strong value for money. Two of Barnet's closest peers, \textbf{Merton (\#1, 95.2\%)} and \textbf{Harrow (\#4, 94.0\%)}, sit inside London's top four, while \textbf{Hillingdon (\#7)}, \textbf{Enfield (\#10)}, and \textbf{Brent (\#13)} also place in the top half. In fact, all eight of Barnet's closest outer-London peers outrank Barnet, averaging \textbf{87.5\%} efficiency.

\begin{table}[htbp]
\centering
\caption{London Efficiency League Table Highlights: Top 5, Bottom 5, and Peer Averages (Constant 2025/26 Prices)}
\label{tab:top_bottom}
\footnotesize
\setlength{\tabcolsep}{3.0pt}
\begin{tabular}{@{}rllrrrrrc@{}}
\toprule
\textbf{Rk} & \textbf{Borough} & \textbf{Area} & \textbf{Spend} & \textbf{Quality} & \textbf{8-Yr Cost} & \textbf{Peer} & \textbf{Composite} & \textbf{Bailout} \\
 & (* = Peer) & & \textbf{(\pounds/res)} & \textbf{Index} & \textbf{Frontier} & \textbf{Frontier} & \textbf{Score} & \textbf{25--27} \\
\midrule
1 & Merton * & Outer & 897 & 54.8 & 98.4\% & 92.0\% & \textbf{95.2\%} & No \\
2 & Haringey & Outer & 1,213 & 52.1 & 96.7\% & 93.3\% & \textbf{95.0\%} & Yes \\
3 & Hammersmith \& Fulham & Inner & 1,201 & 45.8 & 94.8\% & 95.2\% & \textbf{95.0\%} & No \\
4 & Harrow * & Outer & 794 & 42.7 & 97.5\% & 90.5\% & \textbf{94.0\%} & No \\
5 & Wandsworth & Inner & 940 & 51.6 & 96.7\% & 88.7\% & \textbf{92.7\%} & No \\
\midrule
28 & Lewisham & Inner & 1,295 & 46.9 & 82.4\% & 72.0\% & \textbf{77.2\%} & No \\
29 & Southwark & Inner & 1,332 & 46.4 & 75.6\% & 74.9\% & \textbf{75.3\%} & No \\
30 & Camden & Inner & 1,721 & 46.3 & 79.8\% & 69.8\% & \textbf{74.8\%} & No \\
\rowcolor{barnetrow}
\textbf{31} & \textbf{Barnet} & \textbf{Outer} & \textbf{992} & \textbf{44.5} & \textbf{74.3\%} & \textbf{69.9\%} & \textbf{72.1\%} & \textbf{Yes} \\
32 & Croydon & Outer & 1,171 & 47.7 & 71.5\% & 62.6\% & \textbf{67.1\%} & Yes \\
\midrule
 & \emph{London Mean (n=32)} & & \emph{1,157} & \emph{50.0} & \emph{86.5\%} & \emph{81.2\%} & \emph{83.9\%} & \emph{10/32} \\
 & \emph{8 Outer-London Peers Mean} & & \emph{960} & \emph{50.6} & \emph{91.3\%} & \emph{83.7\%} & \emph{87.5\%} & \emph{4/8} \\
\bottomrule
\end{tabular}
\par\smallskip\raggedright\scriptsize
\emph{Notes:} Full 32-borough rankings with 95\% confidence intervals and implied annual gaps appear in Appendix Table~\ref{tab:app_league_32}. Spend is three-year average constant-2025/26 non-education net service expenditure per resident including Waste Disposal Authority levies (2023/24--2025/26). 8-Yr Cost Frontier = Pitt-Lee Panel Net SFA; Peer Frontier = Simar-Wilson bias-corrected VRS DEA-Quality.
\end{table}

\textbf{Barnet ranks 31st of 32 London boroughs} with a Composite Efficiency Score of \textbf{72.1\%} (95\% confidence interval 69.0\%--75.0\%). Only Croydon (\#32, 67.1\%) sits lower, after requiring \pounds611.3m in cumulative emergency bailouts since 2020/21 following three effective-bankruptcy notices.

Crucially, Barnet's bottom-three ranking is not sensitive to which statistical model is chosen:
\begin{itemize}
    \item \textbf{Eight-Year Net Spending Frontier:} Barnet scores 74.3\%, ranking \textbf{29th of 32}.
    \item \textbf{Eight-Year Gross Spending Frontier:} Barnet scores 76.2\%, ranking \textbf{29th of 32}.
    \item \textbf{Core Local Services Only (excluding all social care and housing):} Barnet scores 63.2\%, still ranking \textbf{29th of 32} (and \textbf{31st of 32} in the non-parametric core-services check).
    \item \textbf{Non-Parametric Peer Frontier:} Barnet scores 69.9\%, ranking \textbf{30th of 32}.
\end{itemize}

\begin{figure}[htbp]
    \centering
    \includegraphics[width=0.68\textwidth]{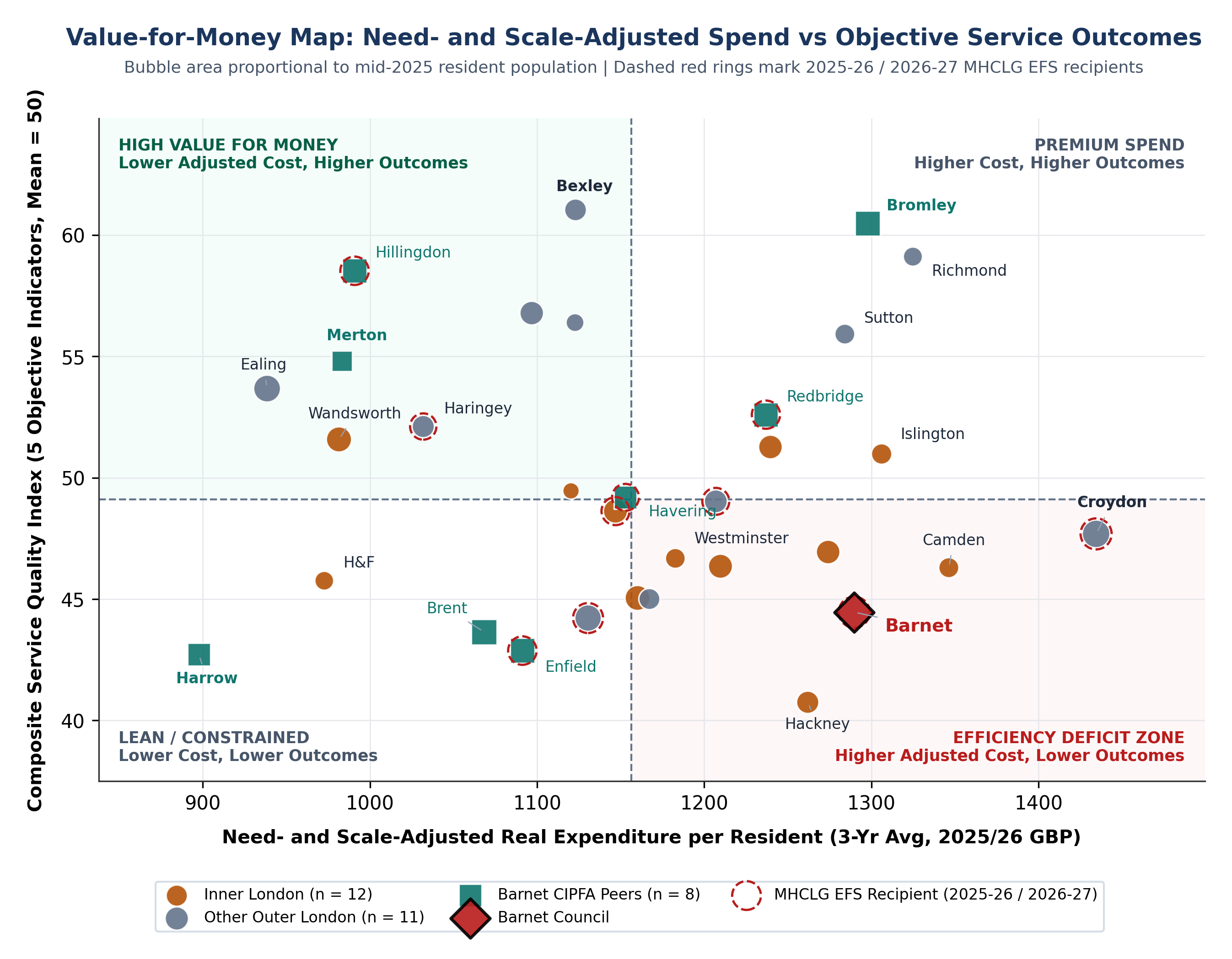}
    \caption{\textbf{Barnet sits squarely in the Efficiency Deficit Zone, combining higher adjusted spending per resident with below-average service quality.} Horizontal axis shows three-year real non-education spending per resident adjusted for local need and population scale; vertical axis shows the five-indicator Service Quality Index. Bubble size reflects population, and dashed red rings mark 2025/26--2026/27 bailout recipients.}
    \label{fig:quadrant}
\end{figure}

Figure~\ref{fig:quadrant} makes the trade-off between spending and service quality visible at a glance. Plotting need- and scale-adjusted spending per resident against the five-dimension Service Quality Index splits London into clear groups:
\begin{itemize}
    \item \textbf{High Value for Money (top-left):} Bexley (quality 61.0), Hillingdon (58.5), Hounslow (56.8), Merton (54.8), Ealing (53.7), and Wandsworth (51.6) achieve strong outcomes at below-median adjusted unit cost.
    \item \textbf{Premium Spend (top-right):} Bromley (60.5), Richmond (59.1), and Sutton (55.9) spend above scale-adjusted predictions, but residents visibly receive top-tier service outcomes in return.
    \item \textbf{Efficiency Deficit Zone (bottom-right):} Barnet (\pounds1,290/resident adjusted cost, quality 44.5), Croydon (\pounds1,434, quality 47.7), Camden (\pounds1,347, quality 46.3), and Hackney (\pounds1,262, quality 40.7) combine above-median adjusted costs with below-median objective outcomes.
\end{itemize}

% ======================================================================
% SECTION 4: WHERE THE GAP LIVES (BARNET SPEND VS OUTCOMES + STEEL-MANNING)
% ======================================================================
\section{Where the Gap Lives: Spending vs Service Quality in Barnet}\label{sec:barnet_gap}

Translating Barnet's efficiency deficit into pounds puts the council's budget crisis into sharp focus. Across Barnet's \pounds404.8m three-year real non-education net spending base, its scale- and need-adjusted regression gap is \textbf{\pounds37.0m per year} (\pounds236 per household). Closing the gap from Barnet's eight-year frontier score (74.3\%) to the London median (84.2\%) equals \textbf{\pounds47.6m per year}. Matching the average frontier efficiency of its eight closest outer-London peers (91.3\%) equals \textbf{\pounds75.4m per year} (\pounds481 per household). Notably, this \pounds37m to \pounds75m empirical range closely brackets both the \pounds45m--\pounds61m transformation opportunity identified by Peopletoo and cited by CIPFA \citep{CIPFA_Barnet2026} and Barnet's own \pounds55.7m (2025/26) and \pounds79.6m (2026/27) emergency bailout approvals.

\begin{figure}[htbp]
    \centering
    \includegraphics[width=0.86\textwidth]{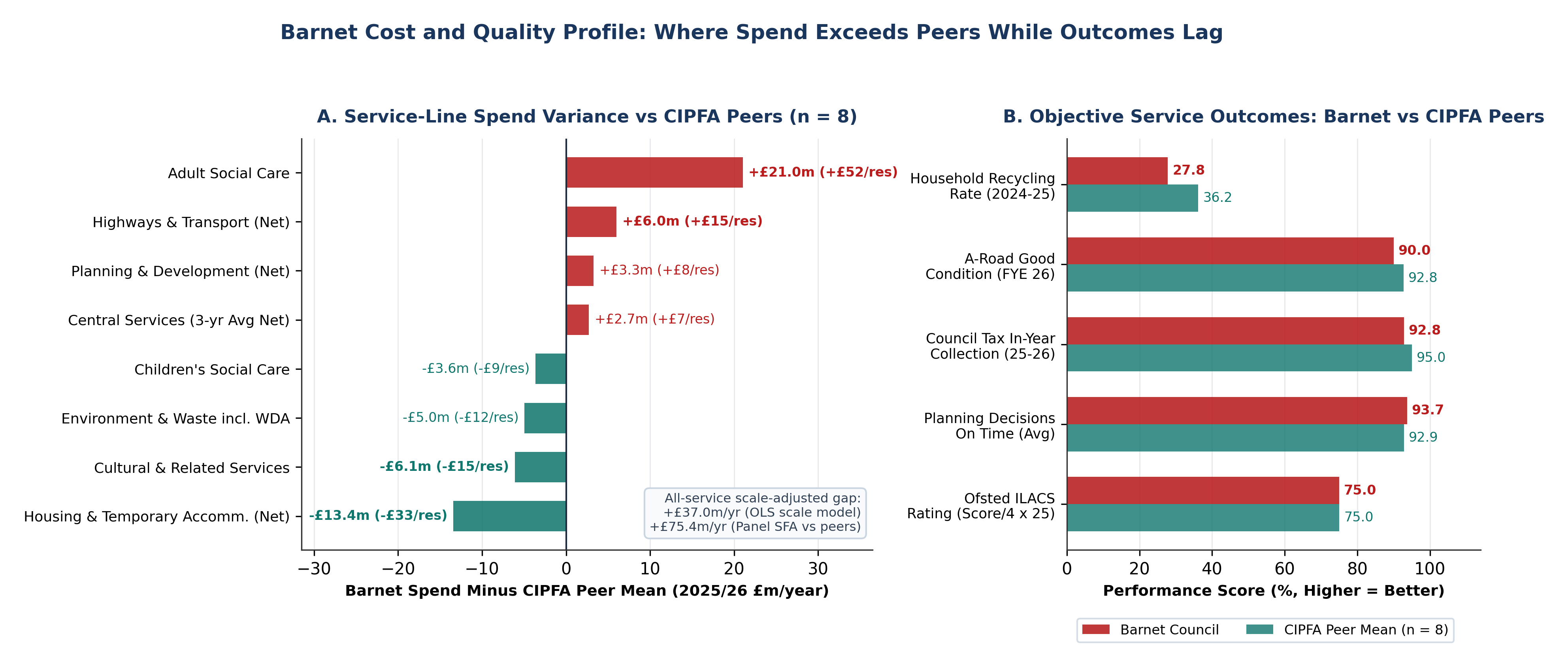}
    \caption{\textbf{Barnet overspends outer-London peers most heavily in Adult Social Care (+\pounds21.0m) and Highways (+\pounds6.0m) while lagging on recycling, road condition, and Council Tax collection.} Panel~A compares Barnet's service-line spending against its eight closest outer-London peers (constant 2025/26 \pounds{}m/year); Panel~B compares all five objective service outcomes.}
    \label{fig:barnet_decomp}
\end{figure}

Figure~\ref{fig:barnet_decomp} and Table~\ref{tab:barnet_decomp_main} pinpoint exactly where Barnet spends more or less than its eight outer-London peers across every service line (full multi-model regression sensitivities appear in Appendix Table~\ref{tab:app_decomp_full}).

\begin{table}[htbp]
\centering
\caption{Barnet Spending vs Its Eight Closest Outer-London Peers by Service Area (Constant 2025/26 Prices)}
\label{tab:barnet_decomp_main}
\footnotesize
\setlength{\tabcolsep}{4pt}
\begin{tabular}{@{}llrrrrr@{}}
\toprule
\textbf{Service Area} & \textbf{Type} & \textbf{Barnet} & \textbf{8-Peer} & \textbf{Gap} & \textbf{Gap} & \textbf{Outer-London} \\
 & & \textbf{(\pounds/res)} & \textbf{(\pounds/res)} & \textbf{(\pounds/res)} & \textbf{(\pounds m/yr)} & \textbf{Need (\pounds/res)} \\
\midrule
Adult Social Care (25/26) & Statutory & 449.0 & 397.4 & $+51.5$ & \textbf{$+21.03$} & $+29.8$ \\
Children's Social Care (25/26) & Statutory & 234.9 & 243.8 & $-8.9$ & $-3.63$ & $-36.3$ \\
Housing \& Homelessness Net (25/26) & Statutory & 73.1 & 106.0 & $-32.9$ & $-13.41$ & $-48.1$ \\
\quad \emph{Memo: Housing / TA Gross} & \emph{Statutory} & \emph{177.3} & \emph{196.4} & \emph{$-19.1$} & \emph{$-7.80$} & \emph{$-43.7$} \\
\midrule
Highways \& Transport Net (25/26) & Core Local & 31.9 & 17.1 & $+14.8$ & \textbf{$+6.02$} & $+25.8$ \\
Planning \& Dev.\ Net (25/26) & Core Local & 21.2 & 13.2 & $+8.0$ & \textbf{$+3.27$} & $+4.0$ \\
Central Services (3-Yr Avg Net) & Core Local & 63.8 & 57.2 & $+6.7$ & \textbf{$+2.72$} & $+10.7$ \\
Environment \& Waste incl.\ Levy & Core Local & 101.4 & 113.5 & $-12.1$ & $-4.95$ & $-14.5$ \\
Culture \& Leisure (25/26) & Core Local & 16.4 & 31.3 & $-15.0$ & $-6.11$ & $-18.3$ \\
\midrule
\rowcolor{barnetrow}
\textbf{All Services Net (3-Yr Avg)} & \textbf{Total} & \textbf{991.9} & \textbf{960.0} & \textbf{$+31.9$} & \textbf{$+13.02$} & \textbf{$+39.8^\dagger$} \\
\bottomrule
\end{tabular}
\par\smallskip\raggedright\scriptsize
\emph{Notes:} Population base = 408,087 (Mid-2025 ONS). Outer-London Need Gap shows Barnet's residual from our need- and scale-adjusted regression across the 20 outer-London boroughs. $^\dagger$Total row reports Barnet's scale- and need-adjusted gap within Outer London (+\pounds39.8/res = +\pounds16.2m/yr); across all 32 London boroughs the gap is +\pounds90.6/res (+\pounds36.97m/yr). Full Huber and 19-borough Outer London figures appear in Appendix Table~\ref{tab:app_decomp_full}.
\end{table}

Four clear operational patterns emerge:
\begin{enumerate}
    \item \textbf{Adult Social Care Is the Largest Peer Overspend (+\pounds21.0m/year):} Barnet spent \pounds449 per resident (\pounds183.2m total) in 2025/26, up 24.3\% in real terms since 2018/19. Its eight outer-London peers averaged \pounds397 per resident. Even after adjusting for deprivation, older residents, and density, Barnet sits \pounds12.2m/year above outer-London predictions (and \pounds9.3m/year above all-London outlier-resistant predictions), echoing CIPFA's benchmarking of \pounds689.71 vs \pounds629.12 per adult \citep[p.~24]{CIPFA_Barnet2026}.
    \item \textbf{Higher Controllable Costs in Highways, Planning, and Central Overheads:} Barnet spends \pounds6.0m/year more than peers on Highways and Transport while delivering \emph{worse} A-road condition (90.0\% good vs 92.8\% for peers). Planning runs \pounds3.3m/year above peers for average decision speed (93.7\% vs 92.9\%). Over three years to smooth out the 2025/26 recharge swing, net Central Services also ran \pounds2.7m/year above peers (and \pounds10.7/resident above outer-London need expectations).
    \item \textbf{Uncollected Council Tax Costs \pounds5.9m to \pounds7.1m in Cashflow:} Barnet collected 92.8\% of its 2025/26 Council Tax within the year, trailing its peers (95.0\%) and Outer London (95.0\%) by 2.2 percentage points. Closing that collection gap would bring in roughly \pounds5.85m/year relative to Outer London norms (and \pounds7.1m across Barnet's \pounds327.0m total collectable debit) without raising tax bills by a single penny.
    \item \textbf{Low Recycling Inflates Waste Disposal Costs:} Barnet's household recycling rate of 27.8\% trails its outer-London peers (36.2\%) by 8.4 percentage points. Sending a larger share of rubbish to residual disposal raises ongoing charges paid to the North London Waste Authority.
\end{enumerate}

\subsection*{Giving the Strongest Counterarguments Their Due}

A fair public-finance assessment must also examine the strongest arguments raised in Barnet's defence. Three genuine external headwinds constrain the council:
\begin{itemize}
    \item \textbf{Statutory Demand Pressures Are Real:} Between 2018/19 and 2025/26, Barnet's real net spending climbed by \pounds35.8m (+24.3\%) in Adult Social Care, \pounds8.5m (+9.7\%) in Children's Social Care, and \pounds15.2m (+104.1\%) in General Fund Housing and homelessness. Although net housing spend per resident remains below peers, gross homelessness spending reached \pounds72.35m in 2025/26, with \textbf{\pounds58.65m (81.1\%)} going to expensive nightly-paid private emergency accommodation. Rising private rents and care fees sit largely outside any single council's control.
    \item \textbf{Historic Council Tax Restraint Limits Revenue:} Barnet's 2026/27 borough Band D Council Tax (\pounds1,622.09, or \pounds2,132.60 including the GLA precept) sits \pounds125.59 below its eight peers (\pounds1,747.68) and \pounds165.99 below Outer London (\pounds1,788.08). Because national referendum caps limit yearly increases, lower historic rises leave Barnet roughly \pounds18m/year short of peer tax income \citep[p.~16]{CIPFA_Barnet2026}.
    \item \textbf{Services Have Not Collapsed:} Barnet's children's services hold an Ofsted ``Good'' rating (with Outstanding features for children in care), adult social care earned a CQC ``Good'' rating in January 2025, and planning speed matches London norms.
\end{itemize}

Yet our data show clearly why these external headwinds \textbf{cannot} explain away Barnet's bottom-two ranking. First, all eight of Barnet's outer-London peers operate in the same London housing, wage, and care markets, yet all eight outrank Barnet on efficiency and six of the eight deliver stronger overall service quality. Second, stripping out \emph{all} social care and housing does not improve Barnet's standing: on strictly controllable local services alone, Barnet still ranks \textbf{29th of 32} (63.2\% vs London's 78.7\% average). Third, identifiable, locally controllable gaps across adult care unit costs (\pounds21.0m), highways, planning, and central overheads (\pounds12.0m), Council Tax collection (\pounds5.9m--\pounds7.1m), agency and consultancy spend (\pounds24.7m), legacy Capita contracts (\pounds27.4m), and senior pay expansion point to \pounds35m--\pounds55m+ in controllable levers that lie directly inside the council's remit.

% ======================================================================
% SECTION 5: RESERVES, DEBT, AND EMERGENCY BAILOUTS
% ======================================================================
\section{From Falling Reserves to \pounds135m in Emergency Bailouts}\label{sec:bailouts}

\begin{figure}[htbp]
    \centering
    \includegraphics[width=0.86\textwidth]{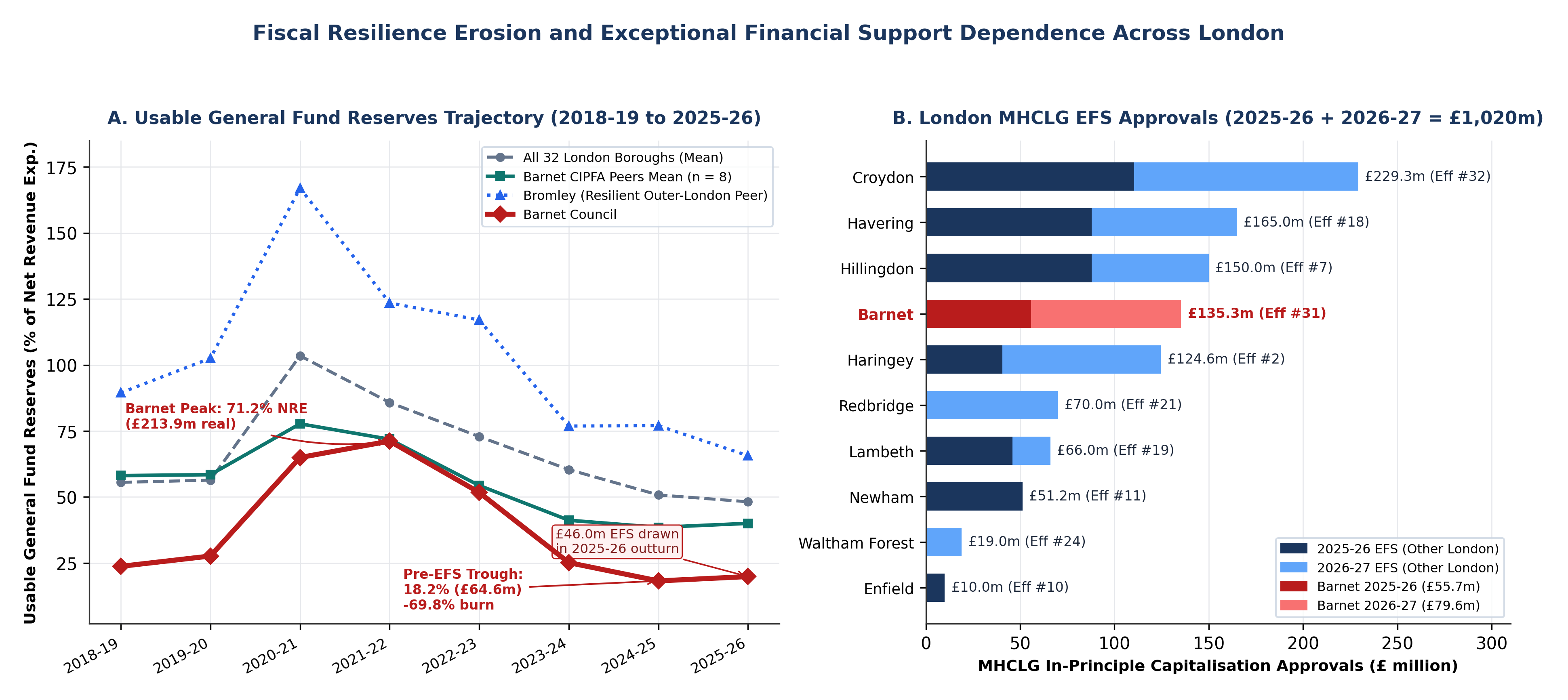}
    \caption{\textbf{Barnet burned 69.8\% of its real reserves in three years before relying on \pounds135.3m in emergency loans, separating ``Double Vulnerability'' boroughs from lean councils hit by reserves shocks.} Panel~A tracks usable General Fund reserves as a share of annual budget; Panel~B lists all ten 2025/26--2026/27 bailout boroughs alongside their London efficiency rank.}
    \label{fig:fiscal_stress}
\end{figure}

Operational inefficiency explains why a council overspends year after year; balance-sheet fragility explains why it runs out of cash and needs government intervention. Figure~\ref{fig:fiscal_stress} tracks usable General Fund reserves across London since 2018/19 (Panel~A) alongside all ten London boroughs approved for \pounds1,020.4m in 2025/26--2026/27 emergency bailout loans (Panel~B; \pounds381.1m was actually drawn in 2025/26 outturn). Full EFS and 32-borough fiscal stress tables appear in Appendix~D.

\subsection*{Two Very Different Paths into Emergency Bailouts}

Comparing all ten bailout boroughs against London's other 22 councils reveals an essential distinction missed by national headlines:
\begin{itemize}
    \item \textbf{Depleted Reserves Trigger Every Bailout:} Bailout boroughs hold less than half the reserve cushion of non-bailout London councils (\textbf{28.1\% vs 57.3\%} of annual budget, a highly significant gap).
    \item \textbf{Some Bailout Boroughs Are Operationally Efficient:} Several councils needing emergency support actually sit near London's efficiency frontier, including \textbf{Haringey (\#2)}, \textbf{Hillingdon (\#7)}, \textbf{Enfield (\#10)}, and \textbf{Newham (\#11)}. Their cash crunches stemmed primarily from acute homelessness surges, heavy existing debt (debt-to-budget ratios of 5.49$\times$ in Haringey, 7.08$\times$ in Newham, and 5.32$\times$ in Enfield), or historic funding squeezes rather than bloated unit costs.
    \item \textbf{Barnet and Croydon Face ``Double Vulnerability'':} Only two councils sit in both London's bottom two for efficiency (Barnet \#31, Croydon \#32) and London's top three on our five-pillar Fiscal Stress Index (\textbf{Barnet \#2 at 98.0/100}, Croydon \#3 at 88.9/100, behind only Haringey at 100.0/100). For Barnet, emergency borrowing reflects both a depleted balance sheet and deeply uncompetitive unit costs.
\end{itemize}

Barnet's own accounts trace how rapidly its financial cushion vanished. After peaking at \textbf{\pounds213.9m} (71.2\% of annual budget) in March 2022 following COVID-19 grant carry-forwards, Barnet's real usable General Fund reserves plunged by \textbf{\pounds149.3m (-69.8\%)} in three years to \pounds64.6m (18.2\%) by March 2025. Reserves edged to \pounds65.3m (19.9\%, with unallocated balances at just \pounds15.1m) in March 2026 \emph{only} because Barnet drew \pounds46.0m in emergency capitalisation; without that bailout, usable reserves would have fallen below \pounds20m.

Over the same period, Barnet's borrowing burden jumped sharply. Real external interest payments rose nearly sevenfold (\textbf{+598.7\%}), from \pounds6.6m in 2018/19 (and \pounds12.5m in 2023/24) to \pounds43.6m in 2024/25 and \textbf{\pounds45.9m in 2025/26} (partially offset by \pounds16.8m in housing-account recharges and \pounds17.0m in treasury receipts, alongside \pounds17.0m in mandatory debt repayment). Total underlying borrowing (Capital Financing Requirement) reached \textbf{\pounds1,448.2m} by March 2026, equal to \textbf{4.41$\times$} its annual budget versus 3.08$\times$ for its outer-London peers (net debt stood at \pounds1,283.0m). Official returns confirm eight council subsidiaries holding \pounds320.8m in reported assets, echoing CIPFA's warning over \pounds404m in service loans and over \pounds300m in unbudgeted depot and SEN capital schemes \citep[pp.~18, 22]{CIPFA_Barnet2026}.

\subsection*{Higher Council Tax Does Not Buy Higher Efficiency}

\begin{figure}[htbp]
    \centering
    \includegraphics[width=0.86\textwidth]{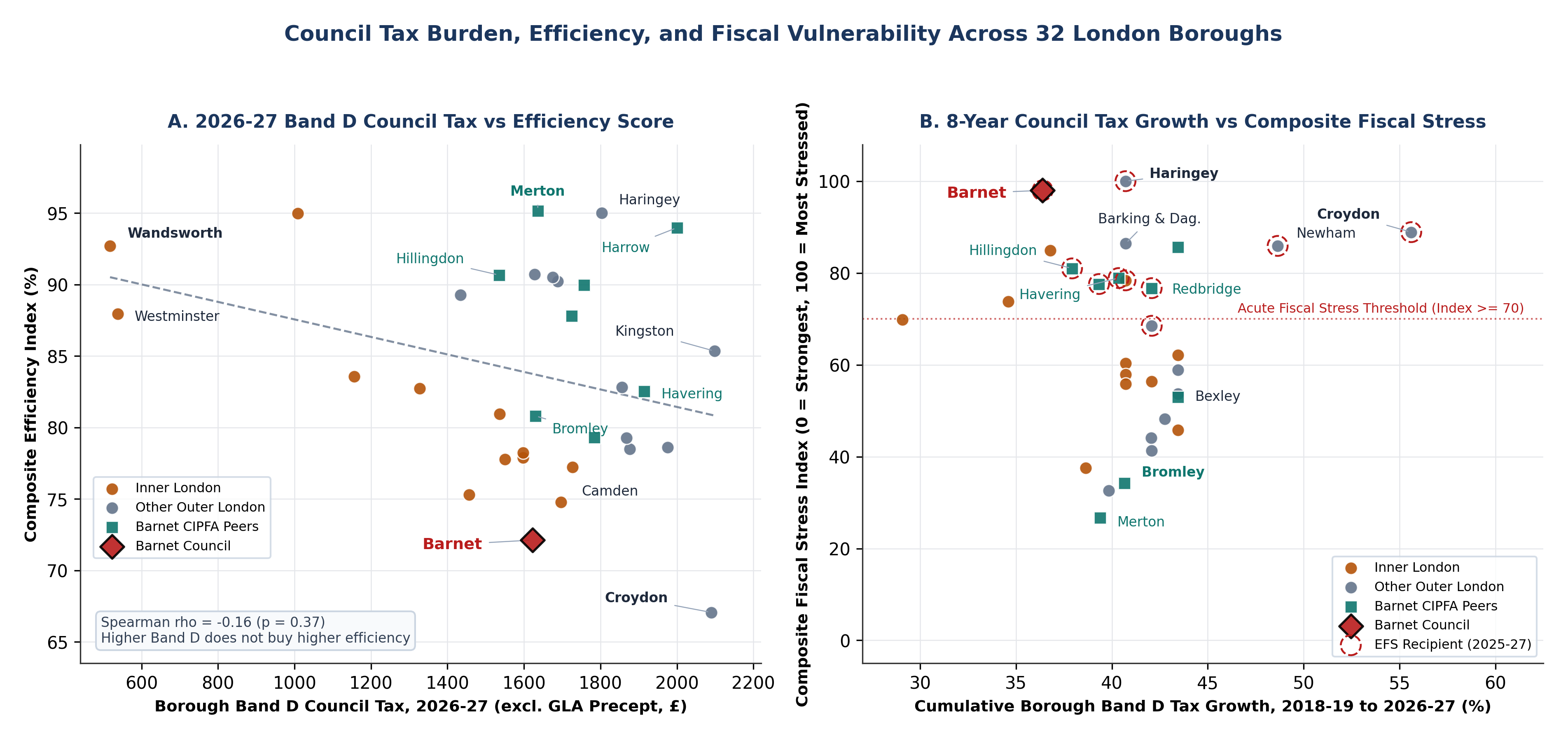}
    \caption{\textbf{Charging higher Council Tax does not deliver higher borough efficiency across London, while Barnet sits trapped in a fiscal pincer of low historic tax growth and acute fiscal stress.} Panel~A compares 2026/27 borough Band D Council Tax against Composite Efficiency; Panel~B plots eight-year Band D growth against the Composite Fiscal Stress Index.}
    \label{fig:ctax}
\end{figure}

Figure~\ref{fig:ctax} tests a common assumption: do councils that levy higher Council Tax deliver better value for money? Across London, the answer is no. Neither 2026/27 borough Band D levels nor eight-year Council Tax rises show any positive link to efficiency or statistically significant gains in service quality (Appendix~D). Wandsworth (\pounds518 borough Band D, efficiency \#5) and Merton (\pounds1,636, efficiency \#1) prove that disciplined operations do not require punitive bills. Barnet, however, caught itself in a squeeze: eight-year Band D growth of 36.4\% trailed Outer London's 42.5\%, leaving a smaller recurring tax base that could not absorb rising interest bills, rapid reserve drawdowns, and bottom-two operational efficiency.

% ======================================================================
% SECTION 6: FORENSIC AUDIT OF 954,773 BARNET PAYMENTS
% ======================================================================
\section{Inside 954,773 Barnet Payments: Subsidiaries, Capita, Agency, and Senior Pay}\label{sec:forensic}

To move from borough-wide accounts down to controllable day-to-day spending, we audited all 44 monthly Expenditure Report CSVs published by Barnet Council from April 2023 through November 2026 (recording payments down to \pounds0.01), alongside six years of Matrix SCM agency disclosures and five official senior pay releases \citep{BarnetOpenData2026}.

\subsection*{First, an Important Open-Data Hygiene Catch}

Before adding up a single supplier total, our data audit uncovered a serious reporting defect in Barnet's published spreadsheets. Eleven of the 44 monthly expenditure CSVs (one in 2023/24, six in 2024/25 during the Oracle ERP cutover, three in 2025/26, and one in 2026/27) plus four of the six Matrix SCM agency files contained \textbf{unlabelled grand-total summary rows} with blank supplier and date fields. Summing the raw downloads blindly would falsely double-count \textbf{\pounds834.42 million} across the expenditure ledger (inflating 2024/25 alone from \pounds868.1m to \pounds1,353.3m). Stripping those stray footer rows leaves \textbf{954,773 clean individual payments} with highly stable annual totals (\pounds854.6m in 2023/24, \pounds868.1m in 2024/25, \pounds868.7m in 2025/26, and \pounds508.8m for April--November 2026). This mirrors CIPFA's May 2026 finding that Barnet's Oracle ERP cutover weakened financial data quality and internal controls \citep[p.~12]{CIPFA_Barnet2026}.

\begin{figure}[htbp]
    \centering
    \includegraphics[width=0.78\textwidth]{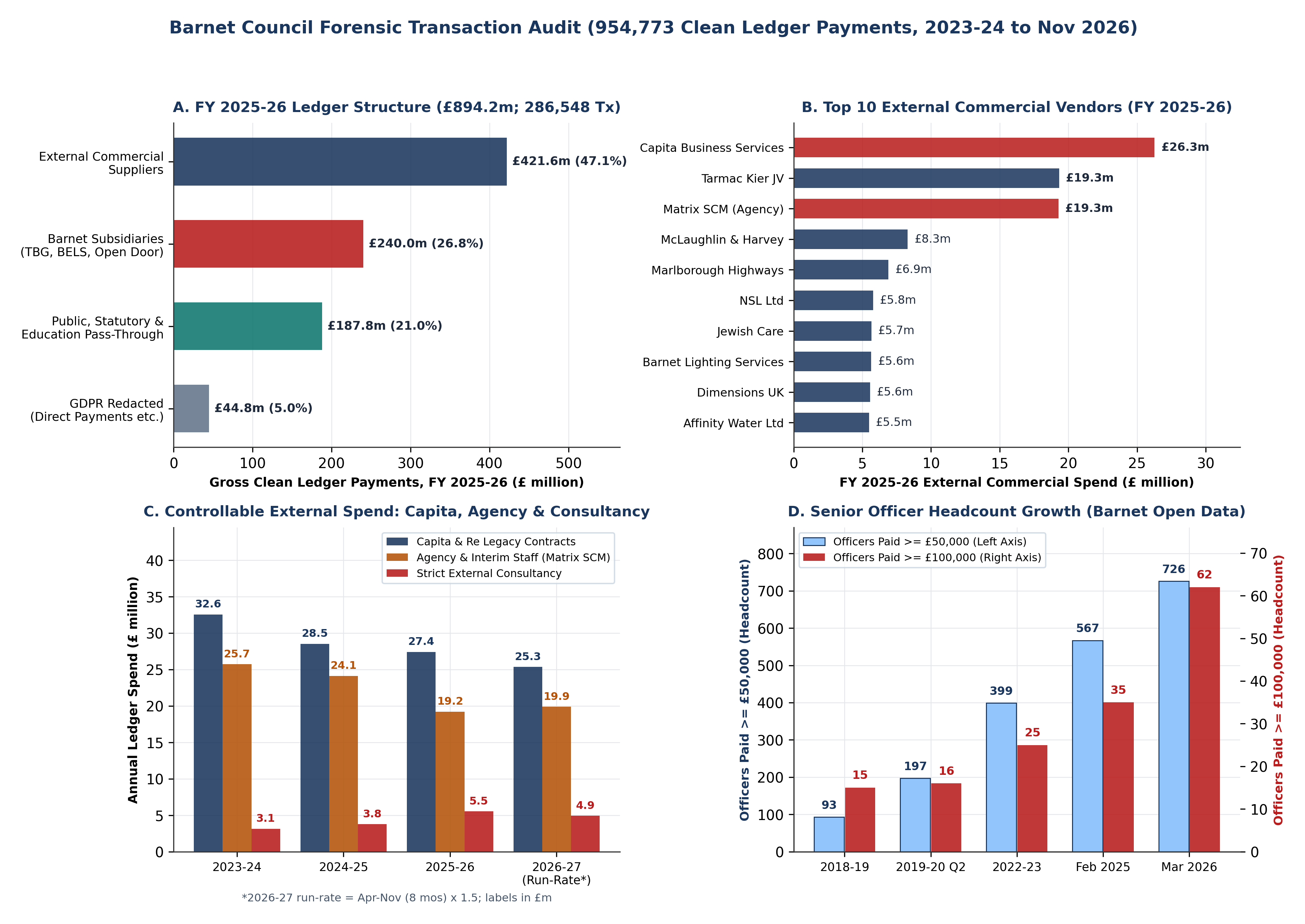}
    \caption{\textbf{More than a quarter of Barnet's \pounds894m gross ledger flows to its own subsidiaries, while Capita remains the top external vendor, strict consultancy jumped +76\%, and \pounds100k+ senior roles nearly doubled in 13 months.} Panel~A breaks down 2025/26 gross payments; Panel~B ranks the top 10 external commercial suppliers; Panel~C tracks Capita/Re, agency, and consultancy spend; Panel~D shows official senior officer headcount growth.}
    \label{fig:barnet_forensic}
\end{figure}

\begin{table}[htbp]
\centering
\caption{Barnet Council Clean Annual Accounts-Payable Ledger Summary (Unlabelled Footer Rows Stripped)}
\label{tab:forensic_main}
\footnotesize
\setlength{\tabcolsep}{3.6pt}
\begin{tabular}{@{}lrrrr@{}}
\toprule
\textbf{Clean Ledger Category} & \textbf{2023/24} & \textbf{2024/25} & \textbf{2025/26} & \textbf{2026/27} \\
 & \textbf{(12 mos)} & \textbf{(12 mos)} & \textbf{(12 mos)} & \textbf{(8 mos YTD)} \\
\midrule
Clean Individual Payments Parsed & 193,547 & 282,049 & 286,548 & 192,629 \\
Total Net Ledger Spend (\pounds m) & 854.58 & 868.14 & 868.71 & 508.83 \\
Total Gross Positive Spend (\pounds m) & 860.33 & 920.56 & 894.16 & 521.31 \\
\midrule
\quad Barnet Subsidiaries (TBG, BELS, Open Door) (\pounds m) & 251.83 & 243.07 & 240.02 & 94.46 \\
\quad External Commercial Suppliers (\pounds m) & 404.95 & 413.61 & 421.58 & 294.58 \\
\quad Public, Statutory \& School Pass-Through (\pounds m) & 159.80 & 223.63 & 187.75 & 100.95 \\
\quad Lawfully Redacted Payments (\pounds m / \%) & 43.74 (5.1\%) & 40.25 (4.4\%) & 44.81 (5.0\%) & 31.31 (6.0\%) \\
\midrule
Legacy Capita \& Regional Enterprise (Re) (\pounds m) & 32.57 & 28.54 & 27.41 & 16.90 \\
Agency \& Interim Staff (Matrix SCM / Ledger) (\pounds m) & 25.72 & 24.13 & 19.21 & 13.26 \\
Strict External Consultancy Fees (\pounds m) & 3.13 & 3.77 & 5.52 & 3.28 \\
General Professional Services (\pounds m) & 22.67 & 17.56 & 14.90 & 6.53 \\
Oracle / Core ERP Software Vendors (\pounds m) & 1.14 & 1.09 & 1.71 & 0.52 \\
\bottomrule
\end{tabular}
\par\smallskip\raggedright\scriptsize
\emph{Notes:} Parsed from 44 monthly CSVs on \url{open.barnet.gov.uk} after removing 11 unlabelled grand-total footer rows. Multiplying eight-month 2026/27 figures (April--November 2026) by 1.5 implies annualised run-rates of \pounds25.3m for Capita/Re, \pounds19.9m for agency staff, and \pounds4.9m for strict external consultancy. Top external vendors, consultancy firms, directorate totals, and concentration metrics appear in Appendix~E.
\end{table}

\subsection*{Five Headline Findings from the Payment Ledger and Senior Pay Files}

Figure~\ref{fig:barnet_forensic} and Table~\ref{tab:forensic_main} highlight five clear controllable spending patterns:
\begin{enumerate}
    \item \textbf{Arms-Length Subsidiaries Receive \pounds240m a Year (26.8\% of Gross Spend):} Across 2023/24--2025/26, Barnet paid \textbf{\pounds734.92m} into its own wholly-owned companies. In 2025/26 alone, outflows reached \pounds189.21m to The Barnet Group Ltd, \pounds26.02m to Barnet Education and Learning Service (BELS), \pounds13.85m to TBG Mosaic, and \pounds8.95m to Open Door Homes Ltd. This scale directly reinforces CIPFA's warning that subsidiary governance and risk limits lag financial exposure \citep[p.~22]{CIPFA_Barnet2026}.
    \item \textbf{Capita Remains the Single Largest External Commercial Supplier (\pounds88.5m in Three Years):} Even after bringing major customer-facing services back in-house, Barnet paid \pounds26.27m to Capita Business Services Ltd in 2025/26 (largely for IT maintenance and support) and \textbf{\pounds88.52m} across Capita and Regional Enterprise (Re) entities over three years. Payments in 2026/27 are tracking at an annualised \pounds25.3m pace.
    \item \textbf{Agency and Interim Staffing Sits Near \pounds19m--\pounds20m a Year (\pounds69.1m in Three Years):} Agency spend fell from \pounds25.72m (2023/24) and \pounds24.13m (2024/25) to \pounds19.21m in 2025/26, reconciling to the exact penny with Matrix SCM disclosures (\pounds19.19m in 2025/26; \pounds13.25m in April--November 2026). In 2026/27, however, it edged back up toward a \pounds19.9m annualised run-rate, led by Children's Family Services (\pounds6.28m in 2025/26), Environment (\pounds5.29m), Adults and Health (\pounds2.43m), Growth (\pounds1.90m), and Strategy and Resources (\pounds1.16m).
    \item \textbf{Strict External Consultancy Jumped +76.4\% During the Bailout Year:} While agency spend eased, strictly coded external consultancy climbed from \pounds3.13m (2023/24) and \pounds3.77m (2024/25) to \textbf{\pounds5.52m in 2025/26}, with \pounds3.28m already spent in the first eight months of 2026/27. Leading three-year advisory and audit recipients include WSP UK Ltd (\pounds1.67m), external auditor Grant Thornton UK LLP (\pounds1.20m), Liberata UK Ltd (\pounds1.18m), and transformation adviser Peopletoo Ltd (\pounds0.92m in 2025/26 alone), alongside \pounds55.13m over three years in broader professional services.
    \item \textbf{\pounds100,000+ Senior Officers Jumped from 35 to 62 in 13 Months (+77.1\%):} Official Transparency Code disclosures show Barnet staff earning \pounds50,000+ expanding from 93 (2018/19) and 399 (2022/23) to 567 (February 2025) and 726 (March 2026). Part of that \pounds50,000+ increase reflects insourcing former Capita staff and wage inflation lifting mid-tier roles over a fixed nominal band. The top pay bracket, however, tells a sharper story: officers earning \textbf{\pounds100,000+} grew more than fourfold from 15 (2018/19) to 25 (2022/23), \textbf{35 (February 2025)}, and \textbf{62 (March 2026)}, jumping 77.1\% in 13 months during an active emergency bailout. Roles paid \pounds150,000+ rose from 2 to 8, Chief Executive base pay rose 8.2\% from \pounds201,456 to \pounds217,894, and the eight-member Corporate Management Team totalled \pounds1.39m in annual base pay.
\end{enumerate}

\subsection*{What Standard Audit Screens Show (and Do Not Show)}

To keep the audit fair and balanced, we also ran standard supplier concentration, invoice-threshold, and digit-pattern screens across 425,263 external commercial invoices (\pounds100 and above) from 2023/24--2025/26 (full results in Appendix~E). Once council subsidiaries and statutory levies are separated, Barnet's external supplier market shows moderate concentration (the top 20 external suppliers account for 32.9\% of external commercial spend). Redacted individual payments stay steady at 4.4\%--5.1\% of gross spend (\pounds44.81m in 2025/26) and consist overwhelmingly of lawful UK GDPR direct care payments (\pounds22.57m), student transfers (\pounds8.25m), and grants (\pounds4.19m).

After adjusting for the natural slope of invoice sizes, there is \textbf{no excess clustering} below \pounds5,000, \pounds25,000, or \pounds100,000 approval thresholds. Modest clustering appears just below \pounds10,000 and \pounds50,000, which warrants routine internal-audit sampling under Barnet's Contract Procedure Rules (which received a ``Limited Assurance'' internal audit opinion in 2024/25 \citep[p.~10]{CIPFA_Barnet2026}) rather than any inference of wrongdoing. Likewise, first-digit invoice patterns mirror standard weekly homecare tariffs and agency day-rates rather than irregular billing.

% ======================================================================
% SECTION 7: PRACTICAL REFORM PRIORITIES AND CONCLUSION
% ======================================================================
\section{Practical Reform Priorities for Barnet and London Local Government}\label{sec:policy}

Our findings point to five concrete, measurable steps for Barnet Council, local scrutiny committees, and national policymakers:
\begin{enumerate}
    \item \textbf{Link Bailout Conditions to Verified Peer Unit Costs, Not Conceptual Savings:} Because CIPFA found only 22\% of tested 2024/25 savings backed by assured budget reductions, MHCLG and Barnet's Financial Sustainability Programme should anchor savings directly to measurable unit-cost convergence with outer-London peers, starting with Adult Social Care (+\pounds52/resident gap) and Highways (+\pounds15/resident gap).
    \item \textbf{Set Hard Prudential Caps and Quarterly P\&L Transparency for Council Subsidiaries:} With \pounds240.0m/year flowing into wholly-owned companies and \pounds404m in service investment loans, Barnet should publish quarterly consolidated subsidiary performance dashboards, adopt strict borrowing exposure caps, and resolve post-2027/28 Housing Revenue Account viability before approving new capital schemes.
    \item \textbf{Close the \pounds6m--\pounds7m Council Tax Collection Gap and Fix Open-Data Controls:} Lifting in-year Council Tax collection from 92.8\% to the Outer London average (95.0\%) would recover roughly \pounds6m--\pounds7m/year in recurring cash without raising Band D bills. Automated export validation should simultaneously eliminate unlabelled grand-total rows from published monthly spending files.
    \item \textbf{Freeze Non-Statutory \pounds100k+ Expansion and Cap Agency and Consultancy Spend:} After a 77\% jump in \pounds100k+ roles in 13 months and a 76\% surge in strict external consultancy to \pounds5.52m during emergency support, Barnet should enforce an independent freeze on non-statutory \pounds100k+ corporate posts, require published return-on-investment cases for consultancy above \pounds50,000, and impose binding directorate agency caps in Children's Services (\pounds6.28m) and Environment (\pounds5.29m).
    \item \textbf{Modernise Waste Collection and Reduce Nightly-Paid Emergency Accommodation:} Revisiting deferred waste service reforms can narrow Barnet's 8.4-point recycling gap (27.8\% vs 36.2\%) and curb disposal levies, while shifting temporary accommodation away from \pounds58.65m/year in nightly-paid private rooms toward leased or acquired supply within firm affordability ceilings.
\end{enumerate}

\subsection*{Three Transparent Caveats}

Three limits of the evidence should be kept clearly in mind. First, our five-indicator Service Quality Index achieves 100\% coverage across all 32 boroughs for roads, recycling, planning, tax collection, and children's services (Ofsted), whereas adult social care user surveys suffer from small sample variance and uneven 2025/26 reporting; Barnet's January 2025 CQC ``Good'' rating is therefore noted qualitatively. Second, Barnet's monthly expenditure CSVs measure cash and invoice disbursements (including capital outlays, housing transfers, and subsidiary payments) and differ by definition from MHCLG net revenue outturn; both datasets are kept strictly separate throughout. Third, efficiency scores measure relative performance against London's observed best-practice councils rather than a theoretical zero-waste ideal.

\subsection*{Conclusion}

Examining 256 audited London borough-years (2018/19--2025/26), five objective service benchmarks, and 954,773 clean Barnet payments shows that London's \pounds1.02 billion bailout wave cannot be reduced to a single slogan. Several efficient London councils ran into emergency borrowing because depleted reserves collided with acute housing and debt shocks. Barnet Council, however, illustrates \emph{double vulnerability}: ranking 31st of 32 boroughs in value for money (72.1\%) and 2nd most fiscally stressed (98.0/100), with a scale- and need-adjusted spending gap of \pounds37m--\pounds75m/year alongside lagging recycling, road quality, and tax collection. Restoring lasting solvency without endless bailout loans or punitive Council Tax hikes requires firm operational grip over adult social care unit costs, controllable corporate and highways overheads, agency and consultancy reliance, subsidiary debt exposure, and revenue collection.

% ======================================================================
% PART II: TECHNICAL APPENDIX
% ======================================================================
\clearpage
\appendix
\renewcommand{\thetable}{A\arabic{table}}
\setcounter{table}{0}
\numberwithin{equation}{section}

\begin{center}
    {\LARGE\bfseries\color{navy} Technical Appendix}\\[0.3em]
    {\normalsize\color{slate} Complete Data Architecture, Econometric Equations, Diagnostics, and 32-Borough Reference Tables}
\end{center}
\vspace{0.3em}

% ======================================================================
% APPENDIX A: DATA ARCHITECTURE & HARMONISATION
% ======================================================================
\section{Official Open Data Architecture, Accounting Codes, and Data Hygiene}\label{app:data}

All empirical results in Part~I derive from 116 archived official UK government statistical releases and Barnet Open Data Portal files retrieved in December 2026. Table~\ref{tab:app_data_sources} inventories the three-layer architecture and exact official table identifiers; direct clickable download URLs are listed in the References.

\begin{table}[htbp]
\centering
\caption{Summary of Official Open Data Sources Archived and Audited (116 Files)}
\label{tab:app_data_sources}
\footnotesize
\begin{tabularx}{\textwidth}{@{}llXl@{}}
\toprule
\textbf{Layer} & \textbf{Source Agency} & \textbf{Datasets and Variables Extracted} & \textbf{Coverage} \\
\midrule
\textbf{Layer 1:} & MHCLG (RO) & Revenue Outturn Summary (\texttt{RS}) and Service Expenditure (\texttt{RSX}) individual LA data (16 ODS files); detailed \texttt{RO4}/\texttt{RO5}/\texttt{RO6} & FY 2018/19 to 2025/26 (32 LAs) \\
Financial & MHCLG (COR) & Capital Outturn Return \texttt{COR\_C} (CFR, MRP, Gross/Net Debt) and \texttt{COR\_E} (Council Subsidiaries) & As at 31 Mar 2026 (32 LAs) \\
Panel & MHCLG (CTax/Exit) & Band D Council Tax live history (\texttt{exc\_PP}, \texttt{Area\_CT}), \texttt{QRC4} in-year collection rates, Exit Payments & FY 2018/19 to 2026/27 (32 LAs) \\
& MHCLG (EFS) & Official Exceptional Financial Support guidance pages and CIPFA Barnet External Assurance Review PDF & FY 2020/21 to 2026/27 \\
& HM Treasury & GDP Deflators at Market Prices (October 2026 Budget update, base 2025/26 = 100) & FY 2018/19 to 2026/27 \\
\midrule
\textbf{Layer 2:} & DfT (\texttt{RDC}) & Road Condition \texttt{RDC0120} (A-roads, 32/32 valid) and \texttt{RDC0130} (unclassified roads) \% red & FYE 2023 to 2026 \\
Outcomes & Defra & Local Authority Collected Waste recycling rates (\texttt{Table\_1}) and Fly-tipping incidents/actions \citep{Defra_Waste2025,Defra_Flytip2025} & FY 2018/19 to 2024/25 \\
\& Demand & MHCLG (Planning) & \texttt{Table\_P151a} (major) and \texttt{Table\_P153} (non-major) planning decisions within statutory/agreed time & 24 mos to Sep 2026 \\
Controls & Ofsted & ILACS local authority children's services inspection judgements as at 31 March 2026 & As at Mar 2026 \\
& ONS \& MHCLG & Mid-Year Population Estimates 2018--2025 (\texttt{MYE2}/\texttt{MYE5}), IoD 2025 File 10, Homelessness \texttt{TA1} & 2018--2026 (32 LAs) \\
\midrule
\textbf{Layer 3:} & Barnet Open Data & 44 monthly Expenditure Report CSVs (all payments down to \pounds0.01; 954,773 clean transactions) & FY 2023/24 to Nov 2026 \\
Barnet & Barnet Open Data & 6 annual Matrix SCM Agency Expenditure CSVs (104,557 clean rows) & FY 2021/22 to Nov 2026 \\
Forensic & Barnet Open Data & Senior Staff Salaries disclosures (\pounds50k+, \pounds100k+, \pounds150k+ bands and CMT pay) & 2018/19 to Mar 2026 \\
\bottomrule
\end{tabularx}
\end{table}

\paragraph{Deflation, Panel Completeness, and Institutional Harmonisation.}
The financial panel is strictly balanced ($N=32$ London boroughs excluding City of London, $T=8$ financial years from FY 2018/19 to FY 2025/26, $NT=256$ borough-years; latest FY 2025/26 figures come from MHCLG's Accredited Official Statistics second release published on 10 December 2026, with 32/32 valid returns every year). All monetary flows and reserve balances are deflated to constant 2025/26 GBP via the HM Treasury October 2026 Budget GDP deflator series: 2018/19 = 76.288, 2019/20 = 78.305, 2020/21 = 82.314, 2021/22 = 82.665, 2022/23 = 88.456, 2023/24 = 93.103, 2024/25 = 96.757, 2025/26 = 100.000 \citep{HMT_GDP2026}.

Three accounting harmonisations are enforced prior to estimation:
\begin{enumerate}
    \item \textbf{Pass-Through Exclusions:} Education (\pounds421.5m in Barnet FY 2025/26, predominantly Dedicated Schools Grant) and Public Health (\pounds20.8m, ring-fenced DHSC grant) are excluded from municipal service expenditure aggregates.
    \item \textbf{Waste Disposal Authority (WDA) Levy Addition:} Across London, 22 Waste Collection Authorities record statutory WDA disposal levies in \texttt{RS} line 732 (\emph{Precepts and Levies: Waste Disposal Authority levy}; Barnet paid \pounds18.70m to the North London Waste Authority in FY 2025/26), whereas 10 unitary-disposal boroughs include collection and disposal directly within \emph{Environmental and regulatory services}. Adding \texttt{RS} line 732 to Environmental and Regulatory expenditure and to Total Non-Education expenditure across all 256 borough-years eliminates a \pounds35--\pounds60/resident structural understatement.
    \item \textbf{Single-Year Recharge Smoothing:} In Barnet's \texttt{RSX} return, net Central Services (\texttt{C7}) dropped from \pounds42.4m (2023/24) and \pounds31.8m (2024/25) to \pounds2.9m in FY 2025/26 despite \pounds67.3m in gross Central Services (\texttt{C3}), driven by a \pounds23.0m one-year increase in \emph{Central Services: Other Income (\texttt{C5})} (from \pounds30.6m to \pounds53.6m). Barking and Dagenham likewise reported negative net Central Services (-\pounds26.7m) in FY 2025/26. Models therefore test three-year smoothed constant-price averages (FY 2023/24--2025/26), eight-year Panel SFA, and Gross Expenditure (\texttt{RSX} \texttt{C3}) alongside Net Expenditure (\texttt{C7}).
\end{enumerate}

\paragraph{Service Quality Index and Zero-Missingness Audit.}
Five complete (32/32) objective indicators are $z$-standardised across the 32 boroughs, averaged equally, and rescaled to mean 50, SD 10: (1) A-road condition $100 - (\text{\% red in DfT \texttt{RDC0120} FYE 2026})$ (London mean 92.1\%, Barnet 90.0\%); (2) Defra \texttt{Table\_1} FY 2024/25 household waste recycling rate (London mean 33.4\%, outer-London 37.3\%, Barnet 27.8\%); (3) simple average of MHCLG \texttt{Table\_P151a} major and \texttt{Table\_P153} non-major planning timeliness over 24 months to September 2026 (London mean 93.7\%, Barnet 93.7\%); (4) MHCLG \texttt{QRC4} FY 2025/26 Council Tax in-year collection rate (London mean 94.3\%, outer-London 95.2\%, Barnet 92.8\%); and (5) Ofsted ILACS overall rating at 31 March 2026 mapped numerically (Outstanding = 4, Good = 3, Requires Improvement = 2, Inadequate = 1; London mean 3.38, Barnet 3.00). All 25 core modelling variables exhibit zero missingness across all 32 boroughs.

\paragraph{Barnet CSV Footer-Row Hygiene Audit and Legal Neutrality.}
Auditing all 44 Barnet monthly Expenditure Report CSVs (FY 2023/24 to November 2026) and six Matrix SCM agency files identified unlabelled grand-total footer rows (blank supplier and payment-date fields) in 11 of 44 monthly CSVs (1 in 2023/24, 6 in 2024/25 during Oracle ERP cutover, 3 in 2025/26, and 1 in 2026/27) and 4 of 6 Matrix SCM files. Uncleaned summation would double-count \pounds834.42m in the monthly ledger (inflating FY 2024/25 from \pounds868.14m to \pounds1,353.28m) and exactly double Matrix SCM totals in FY 2022/23 and FY 2026/27 YTD. Stripping these rows yields 954,773 clean expenditure records and 104,557 clean agency rows. In keeping with Section~\ref{sec:intro}, all technical diagnostics in Appendices~A--E are strictly descriptive statistical and accounting checks; they carry no allegation or implication of fraud, corruption, misconduct, or illegality by any local authority, councillor, officer, or vendor.

% ======================================================================
% APPENDIX B: ECONOMETRIC SPECIFICATIONS & SFA ESTIMATES
% ======================================================================
\section{Econometric Models and Cost Frontier Parameter Estimates}\label{app:econometrics}

\subsection{Need- and Scale-Adjusted Expenditure Regressions}
For 3-year smoothed (FY 2023/24--2025/26) and FY 2025/26 non-education expenditure per resident ($y_i$), as well as each of the eight service lines, we estimate:
\begin{equation}\label{eq:need_ols}
    y_i = \beta_0 + \beta_1\text{IMD}_i + \beta_2\text{Pct65+}_i + \beta_3\text{Pct0--17}_i + \beta_4\text{TA}_i + \beta_5\ln(\text{Dens}_i) + \beta_6\text{Qual}_i + \beta_7\ln(\text{Pop}_i) + \varepsilon_i,
\end{equation}
where $\text{IMD}_i$ is the IoD 2025 average score, $\text{Pct65+}_i$ and $\text{Pct0--17}_i$ are ONS age-structure shares, $\text{TA}_i$ is households in temporary accommodation per 1,000 households (March 2026), $\ln(\text{Dens}_i)$ is log population density ($\text{pop/km}^2$), $\text{Qual}_i$ is the five-dimension Composite Service Quality Index, and $\ln(\text{Pop}_i)$ captures municipal economies of scale. We estimate~\eqref{eq:need_ols} via: (i) OLS with MacKinnon-White HC3 heteroskedasticity-robust standard errors; (ii) canonical Huber M-estimation via iteratively reweighted least squares ($c=1.345$); (iii) Leave-One-Out (Jackknife) cross-validation; and (iv) an Outer-London-only specification ($n=20$).

Including $\ln(\text{Pop}_i)$ yields $\hat{\beta}_{\ln\text{Pop}} = -330.84$ (HC3 $p=0.0459$), raising cross-sectional $R^2$ from $0.664$ to $0.729$. Without scale adjustment, Barnet's residual is $-\text{\pounds}27.5$/resident; adding $\ln(\text{Pop}_i)$ flips Barnet's residual sharply positive to $+\text{\pounds}90.6$/resident ($+\text{\pounds}36.97$m/year, \pounds236/household; Jackknife out-of-sample residual $+\text{\pounds}126.0$/resident). Deprivation raises predicted spend cleanly ($+\text{\pounds}18.09$/resident per IMD point, $p=0.066$).

\subsection{Panel and Cross-Sectional Stochastic Frontier Analysis (SFA)}
Following \citet{Aigner1977}, \citet{PittLee1981}, and \citet{Kumbhakar2000}, we estimate a log-linear stochastic cost frontier across all 256 audited borough-years ($i=1,\dots,32$; $t=1,\dots,8$):
\begin{equation}\label{eq:sfa_panel}
    \ln C_{it} = \alpha_t + \beta_1 \ln \text{Pop}_{it} + \beta_2 \ln \text{Quality}_i + \mathbf{z}_{it}'\boldsymbol{\delta} + v_{it} + u_i,
\end{equation}
where $C_{it}$ is constant-2025/26 real total non-education service expenditure (including WDA levy) in \pounds{}m, $\alpha_t$ are financial-year fixed effects, $\mathbf{z}_{it}$ contains IMD 2025, demographic age shares, $\ln(1+\text{TA}_i)$, and $\ln(\text{Density}_{it})$, $v_{it} \stackrel{\text{iid}}{\sim} \mathcal{N}(0, \sigma_v^2)$ is two-sided statistical noise, and $u_i \stackrel{\text{iid}}{\sim} \mathcal{N}^+(0, \sigma_u^2)$ is persistent non-negative cost inefficiency.

\paragraph{Resolving Waldman's (1982) Small-$N$ Skewness Boundary.}
In the 32-borough cross-section, single-year log-net-expenditure OLS residuals exhibit mild negative skewness ($-0.344$), under which \citet{Waldman1982} showed unconstrained Half-Normal MLE collapses onto the boundary $\hat{\sigma}_u \to 0$. Pooling all eight financial years in the exact \citet{PittLee1981} likelihood identifies $\sigma_v$ tightly from $32 \times 7 = 224$ within-borough degrees of freedom and $u_i$ from persistent between-borough elevation, yielding overwhelming likelihood-ratio rejections of zero inefficiency ($\text{LR}=176.9$, $p=1.16\times 10^{-40}$, $\gamma=0.871$ for Net Spend; $\text{LR}=194.0$, $p=2.09\times 10^{-44}$, $\gamma=0.871$ for Gross Spend; $\text{LR}=120.3$, $p=2.68\times 10^{-28}$, $\gamma=0.817$ for strictly controllable non-statutory spend).

We verify temporal stability using the \citet{BatteseCoelli1992} time-varying decay model $u_{it} = u_i \exp(-\eta(t-T))$, finding $\hat{\eta}=+0.0171$ ($\text{LR}=0.72$, $p=0.396$), confirming persistent structural efficiency differentials. We also estimate cross-sectional Half-Normal and Exponential frontiers on 3-year Gross Spend (which displays positive OLS skewness $+0.740$), obtaining $\rho=0.961$ across distributional assumptions. Borough cost efficiency is computed via the exact \citet{BatteseCoelli1988} conditional expectation $\text{CE}_i = \mathbb{E}[\exp(-u_i) \mid \boldsymbol{\varepsilon}_i]$ with exact \citet{HorraceSchmidt1996} 95\% confidence intervals. Table~\ref{tab:app_sfa_params} reports full parameter estimates across all five SFA specifications.

\begin{table}[htbp]
\centering
\caption{Stochastic Frontier Analysis (SFA) Cost Frontier Parameter Estimates (256 Borough-Years and 32-Borough Cross-Section)}
\label{tab:app_sfa_params}
\footnotesize
\begin{tabular}{@{}lrrrrr@{}}
\toprule
\textbf{Variable / Diagnostic} & \textbf{Panel Net} & \textbf{Panel Gross} & \textbf{Panel Ctrl.} & \textbf{CS Gross} & \textbf{CS Gross} \\
 & \textbf{(8-yr, HN)} & \textbf{(8-yr, HN)} & \textbf{(8-yr, HN)} & \textbf{(3-yr, HN)} & \textbf{(3-yr, Exp)} \\
\midrule
Intercept & $-0.9826$ & $1.8822$ & $9.6991$ & $1.3062$ & $1.3478$ \\
$\ln(\text{Population})$ & $0.6177$ & $0.4425$ & $0.1520$ & $0.4749$ & $0.4362$ \\
$\ln(\text{Service Quality Index})$ & $-0.0151$ & $0.0098$ & $-0.2982$ & $0.0428$ & $0.0329$ \\
IMD 2025 Average Score & $0.0243$ & $0.0245$ & $0.0270$ & $0.0195$ & $0.0193$ \\
Share Aged 65+ (\%) & $-0.0026$ & $-0.0098$ & $-0.0374$ & $-0.0212$ & $-0.0212$ \\
Share Aged 0--17 (\%) & $-0.0400$ & $-0.0507$ & $-0.0893$ & $-0.0459$ & $-0.0348$ \\
$\ln(1 + \text{TA per 1,000 HH})$ & $0.0420$ & $0.1278$ & $-0.0217$ & $0.0528$ & $0.0791$ \\
$\ln(\text{Density, pop/km}^2)$ & $-0.1227$ & $-0.1415$ & $-0.4232$ & $-0.0796$ & $-0.0564$ \\
\midrule
Year Fixed Effects (7 FY dummies) & Yes & Yes & Yes & No & No \\
Observations ($NT$ or $N$) & 256 & 256 & 256 & 32 & 32 \\
$\hat{\sigma}_u$ (Inefficiency SD) & $0.1842$ & $0.1807$ & $0.3034$ & $0.1771$ & $0.1213$ \\
$\hat{\sigma}_v$ (Noise SD) & $0.0710$ & $0.0695$ & $0.1434$ & $0.0067$ & $0.0302$ \\
$\hat{\gamma} = \hat{\sigma}_u^2 / (\hat{\sigma}_u^2 + \hat{\sigma}_v^2)$ & $0.8707$ & $0.8711$ & $0.8174$ & $0.9986$ & n/a \\
Log-Likelihood & $268.47$ & $274.05$ & $94.52$ & $31.63$ & $29.56$ \\
One-Sided LR Test vs OLS & $176.89$ & $194.04$ & $120.33$ & $11.08$ & n/a \\
LR $p$-value & $<10^{-39}$ & $<10^{-43}$ & $<10^{-27}$ & $0.0004$ & n/a \\
\bottomrule
\end{tabular}
\par\smallskip\raggedright\scriptsize
\emph{Notes:} Dependent variable is $\ln(\text{real total expenditure in 2025/26 \pounds{}m})$. Panel models apply \citet{PittLee1981} exact MLE across 32 boroughs $\times$ 8 years (FY 2018/19 to 2025/26). Panel Ctrl.\ covers strictly controllable non-statutory gross spend (Central, Env/WDA, Highways, Planning, Culture). CS Gross models estimate 3-year smoothed FY 2023/24--2025/26 gross spend under Half-Normal (HN) and Exponential (Exp) inefficiency (Spearman $\rho = 0.961$).
\end{table}

\subsection{Input-Oriented VRS DEA with Simar-Wilson (1998) Bootstrap}
To relax parametric functional-form assumptions, we estimate non-parametric Input-Oriented Variable Returns to Scale (VRS) Data Envelopment Analysis \citep{Banker1984}:
\begin{equation}\label{eq:dea}
    \hat{\theta}_k = \min_{\theta, \boldsymbol{\lambda}} \theta \quad \text{s.t.} \quad \mathbf{X}^\top \boldsymbol{\lambda} \le \theta \mathbf{x}_k,\;\; \mathbf{Y}^\top \boldsymbol{\lambda} \ge \mathbf{y}_k,\;\; \mathbf{1}^\top \boldsymbol{\lambda} = 1,\;\; \boldsymbol{\lambda} \ge \mathbf{0}.
\end{equation}
We correct finite-sample upward bias via \citet{SimarWilson1998} smooth homogeneous bootstrap (Algorithm~\#1, $B=2{,}000$ replications with Silverman reflection bandwidth), yielding bias-corrected scores $\tilde{\theta}_k$ and centered 95\% confidence intervals across three specifications:
\begin{itemize}
    \item \textbf{DEA-QualityPerCap (Primary Non-Parametric Model):} Input is need- and scale-normalised cost per resident ($x_k = y_k \cdot \bar{\hat{y}}_{\text{need}} / \hat{y}_{\text{need},k}$, adjusted strictly for exogenous IMD, age shares, TA, density, and population scale, never quality); outputs are all five objective service quality indicators.
    \item \textbf{DEA-Total:} Input is 3-year real non-education net spend (\pounds{}m); outputs are four quality- and need-weighted municipal service volumes.
    \item \textbf{DEA-Controllable:} Input is strictly controllable non-statutory gross spend (\pounds{}m, excluding social care and housing); outputs are four local operational volumes (roads, recycling tonnage, planning, Council Tax base).
\end{itemize}
The headline \textbf{Composite Efficiency Index (0--100\%)} averages Pitt-Lee Panel Net SFA (50\%) and Simar-Wilson bias-corrected VRS DEA-Quality (50\%).

% ======================================================================
% APPENDIX C: COMPLETE 32-BOROUGH EFFICIENCY TABLE & ROBUSTNESS
% ======================================================================
\clearpage
\section{Complete 32-Borough Efficiency Rankings and Robustness Checks}\label{app:league}

Table~\ref{tab:app_league_32} reports the full 32-borough efficiency league table with 95\% confidence intervals and implied annual SFA gaps relative to Barnet's eight outer-London CIPFA peers. Table~\ref{tab:app_corr_matrix} confirms strong rank convergence across all nine econometric specifications (the Composite Index correlates at $\rho=0.875$ with Panel Net SFA, $\rho=0.856$ with bias-corrected DEA-Quality, and $\rho=0.896$ with scale-adjusted OLS residuals; Half-Normal vs Exponential cross-sectional Gross SFA correlates at $\rho=0.961$). Table~\ref{tab:app_decomp_full} preserves all nine columns of Barnet's multi-model service-line cost decomposition.

\begin{table}[htbp]
\centering
\caption{Complete 32-Borough London Efficiency League Table (Constant 2025/26 GBP; 1 = Most Efficient)}
\label{tab:app_league_32}
\scriptsize
\setlength{\tabcolsep}{2.4pt}
\begin{tabular}{@{}rllrrrrrrrc@{}}
\toprule
\textbf{Rk} & \textbf{Borough} & \textbf{Area} & \textbf{Spend} & \textbf{Qual.} & \textbf{Panel SFA} & \textbf{95\% CI} & \textbf{DEA-BC} & \textbf{Comp.} & \textbf{SFA Gap} & \textbf{EFS} \\
 & (* = CIPFA Peer) & & \textbf{(\pounds/res)} & \textbf{Idx} & \textbf{(\%)} & \textbf{(\%)} & \textbf{(\%)} & \textbf{(\%)} & \textbf{(\pounds m)} & \textbf{25--27} \\
\midrule
1 & Merton * & Outer & 897 & 54.8 & 98.35 & [95.2, 99.9] & 91.95 & \textbf{95.15} & $-15.1$m & No \\
2 & Haringey & Outer & 1,213 & 52.1 & 96.74 & [92.6, 99.8] & 93.30 & \textbf{95.02} & $-19.1$m & Yes \\
3 & Hammersmith \& Fulham & Inner & 1,201 & 45.8 & 94.79 & [90.3, 99.0] & 95.18 & \textbf{94.99} & $-8.6$m & No \\
4 & Harrow * & Outer & 794 & 42.7 & 97.47 & [93.6, 99.9] & 90.49 & \textbf{93.98} & $-14.5$m & No \\
5 & Wandsworth & Inner & 940 & 51.6 & 96.66 & [92.5, 99.8] & 88.73 & \textbf{92.70} & $-18.6$m & No \\
6 & Ealing & Outer & 900 & 53.7 & 96.79 & [92.6, 99.8] & 84.66 & \textbf{90.72} & $-20.8$m & No \\
7 & Hillingdon * & Outer & 863 & 58.5 & 96.55 & [92.3, 99.7] & 84.76 & \textbf{90.66} & $-16.1$m & Yes \\
8 & Hounslow & Outer & 1,028 & 56.8 & 95.97 & [91.6, 99.6] & 85.08 & \textbf{90.52} & $-15.6$m & No \\
9 & Barking \& Dagenham & Outer & 970 & 45.0 & 95.96 & [91.6, 99.6] & 84.47 & \textbf{90.22} & $-11.7$m & No \\
10 & Enfield * & Outer & 1,051 & 42.9 & 96.63 & [92.4, 99.8] & 83.29 & \textbf{89.96} & $-20.0$m & Yes \\
11 & Newham & Outer & 1,139 & 44.2 & 95.19 & [90.8, 99.3] & 83.34 & \textbf{89.26} & $-18.1$m & Yes \\
12 & Westminster & Inner & 1,682 & 46.7 & 97.21 & [93.2, 99.8] & 78.68 & \textbf{87.94} & $-23.0$m & No \\
13 & Brent * & Outer & 1,110 & 43.6 & 93.63 & [89.2, 98.2] & 81.98 & \textbf{87.80} & $-9.8$m & No \\
14 & Kingston upon Thames & Outer & 1,053 & 56.4 & 86.20 & [82.1, 90.5] & 84.48 & \textbf{85.34} & $+10.2$m & No \\
15 & Kensington \& Chelsea & Inner & 1,562 & 49.5 & 82.49 & [78.5, 86.6] & 84.62 & \textbf{83.56} & $+22.0$m & No \\
16 & Bexley & Outer & 897 & 61.0 & 80.96 & [77.1, 85.0] & 84.68 & \textbf{82.82} & $+26.2$m & No \\
17 & Tower Hamlets & Inner & 1,283 & 45.0 & 84.21 & [80.2, 88.4] & 81.23 & \textbf{82.72} & $+33.4$m & No \\
18 & Havering * & Outer & 972 & 49.2 & 86.88 & [82.7, 91.2] & 78.18 & \textbf{82.53} & $+13.3$m & Yes \\
19 & Lambeth & Inner & 1,316 & 48.6 & 81.52 & [77.6, 85.6] & 80.37 & \textbf{80.94} & $+44.5$m & Yes \\
20 & Bromley * & Outer & 1,020 & 60.5 & 76.93 & [73.3, 80.8] & 84.68 & \textbf{80.81} & $+54.1$m & No \\
21 & Redbridge * & Outer & 977 & 52.6 & 84.27 & [80.2, 88.5] & 74.34 & \textbf{79.31} & $+24.3$m & Yes \\
22 & Sutton & Outer & 1,050 & 55.9 & 73.53 & [70.0, 77.2] & 85.00 & \textbf{79.26} & $+43.8$m & No \\
23 & Richmond upon Thames & Outer & 1,132 & 59.1 & 72.83 & [69.4, 76.5] & 84.38 & \textbf{78.60} & $+45.1$m & No \\
24 & Waltham Forest & Outer & 1,141 & 49.0 & 82.22 & [78.3, 86.3] & 74.78 & \textbf{78.50} & $+32.3$m & Yes \\
25 & Greenwich & Inner & 1,192 & 51.3 & 79.01 & [75.2, 82.9] & 77.44 & \textbf{78.22} & $+48.4$m & No \\
26 & Islington & Inner & 1,687 & 51.0 & 77.68 & [74.0, 81.5] & 78.13 & \textbf{77.90} & $+56.7$m & No \\
27 & Hackney & Inner & 1,451 & 40.7 & 83.63 & [79.6, 87.8] & 71.93 & \textbf{77.78} & $+32.6$m & No \\
28 & Lewisham & Inner & 1,295 & 46.9 & 82.40 & [78.5, 86.5] & 72.02 & \textbf{77.21} & $+38.2$m & No \\
29 & Southwark & Inner & 1,332 & 46.4 & 75.63 & [72.0, 79.4] & 74.92 & \textbf{75.28} & $+71.6$m & No \\
30 & Camden & Inner & 1,721 & 46.3 & 79.76 & [75.9, 83.7] & 69.78 & \textbf{74.77} & $+47.3$m & No \\
\rowcolor{barnetrow}
\textbf{31} & \textbf{Barnet} & \textbf{Outer} & \textbf{992} & \textbf{44.5} & \textbf{74.34} & \textbf{[70.8, 78.0]} & \textbf{69.91} & \textbf{72.12} & \textbf{+\pounds75.4m} & \textbf{Yes} \\
32 & Croydon & Outer & 1,171 & 47.7 & 71.52 & [68.1, 75.1] & 62.59 & \textbf{67.06} & $+104.2$m & Yes \\
\midrule
 & \emph{London Mean (n=32)} & & \emph{1,157} & \emph{50.0} & \emph{86.50} & & \emph{81.23} & \emph{83.86} & & \emph{10/32} \\
 & \emph{CIPFA Peers Mean (n=8)} & & \emph{960} & \emph{50.6} & \emph{91.34} & & \emph{83.71} & \emph{87.53} & & \emph{4/8} \\
\bottomrule
\end{tabular}
\par\smallskip\raggedright\scriptsize
\emph{Notes:} Spend = 3-year smoothed (FY 2023/24--2025/26) real non-education net expenditure incl.\ WDA levy per resident. Qual.\ Idx = 5-dimension Composite Service Quality Index (mean 50, SD 10). SFA Gap vs Peers = implied annual cost reduction (negative = outperforming peer average) relative to CIPFA peer mean Panel SFA efficiency (91.34\%). Barnet's individual model scores and ranks: Panel Net SFA 74.34\% [70.78\%, 78.02\%] (\#29/32); Panel Gross SFA 76.15\% (\#29/32); Panel Controllable SFA 63.16\% (\#29/32); Cross-Sectional Gross SFA Half-Normal 74.74\% / Exponential 76.81\% (\#30/32); Simar-Wilson BC VRS DEA-Quality 69.91\% [67.19\%, 71.99\%] (\#30/32); BC VRS DEA-Controllable 23.37\% (\#31/32).
\end{table}

\begin{table}[htbp]
\centering
\caption{Cross-Method Spearman Rank Correlation Matrix Across Nine Econometric Specifications ($N=32$)}
\label{tab:app_corr_matrix}
\scriptsize
\setlength{\tabcolsep}{3.1pt}
\begin{tabular}{@{}lrrrrrrrrr@{}}
\toprule
\textbf{Method} & \textbf{Comp.} & \textbf{SFA-PN} & \textbf{SFA-PG} & \textbf{SFA-HN} & \textbf{SFA-Ex} & \textbf{DEA-Q} & \textbf{DEA-T} & \textbf{OLS-Sc} & \textbf{DEA-C} \\
\midrule
Composite Index & 1.000 & 0.875 & 0.611 & 0.660 & 0.679 & 0.856 & 0.649 & 0.896 & 0.378 \\
SFA Panel Net (8-yr) & 0.875 & 1.000 & 0.629 & 0.570 & 0.583 & 0.544 & 0.468 & 0.806 & 0.306 \\
SFA Panel Gross (8-yr) & 0.611 & 0.629 & 1.000 & 0.802 & 0.814 & 0.429 & 0.407 & 0.634 & 0.659 \\
SFA Cross-Sec Gross (HN) & 0.660 & 0.570 & 0.802 & 1.000 & 0.961 & 0.578 & 0.480 & 0.753 & 0.553 \\
SFA Cross-Sec Gross (Exp) & 0.679 & 0.583 & 0.814 & 0.961 & 1.000 & 0.574 & 0.561 & 0.743 & 0.585 \\
DEA-Quality (Bootstrap BC) & 0.856 & 0.544 & 0.429 & 0.578 & 0.574 & 1.000 & 0.666 & 0.732 & 0.343 \\
DEA-Total (Bootstrap BC) & 0.649 & 0.468 & 0.407 & 0.480 & 0.561 & 0.666 & 1.000 & 0.585 & 0.599 \\
Scale-Need OLS Residual & 0.896 & 0.806 & 0.634 & 0.753 & 0.743 & 0.732 & 0.585 & 1.000 & 0.438 \\
DEA-Controllable (BC) & 0.378 & 0.306 & 0.659 & 0.553 & 0.585 & 0.343 & 0.599 & 0.438 & 1.000 \\
\bottomrule
\end{tabular}
\end{table}

\begin{table}[htbp]
\centering
\caption{Full Multi-Model Barnet Service-Line Cost Decomposition (Constant 2025/26 GBP)}
\label{tab:app_decomp_full}
\scriptsize
\setlength{\tabcolsep}{3.5pt}
\begin{tabular}{@{}llrrrrrrr@{}}
\toprule
\textbf{Service Line} & \textbf{Type} & \textbf{Barnet} & \textbf{CIPFA} & \textbf{Outer} & \textbf{vs Peers} & \textbf{vs Peers} & \textbf{Outer-20} & \textbf{Huber} \\
 & & \textbf{(\pounds/res)} & \textbf{(\pounds/res)} & \textbf{(\pounds/res)} & \textbf{(\pounds/res)} & \textbf{(\pounds m/yr)} & \textbf{(\pounds/res)} & \textbf{(\pounds m)} \\
\midrule
Adult Social Care (25/26) & Stat. & 449.0 & 397.4 & 412.1 & $+51.5$ & $+21.03$ & $+29.8$ & $+9.27$ \\
Children's Social Care (25/26) & Stat. & 234.9 & 243.8 & 272.1 & $-8.9$ & $-3.63$ & $-36.3$ & $-13.35$ \\
Housing / TA Net (25/26) & Stat. & 73.1 & 106.0 & 120.5 & $-32.9$ & $-13.41$ & $-48.1$ & $-23.95$ \\
\quad \emph{Memo: Housing / TA Gross} & \emph{Stat.} & \emph{177.3} & \emph{196.4} & \emph{222.0} & \emph{$-19.1$} & \emph{$-7.80$} & \emph{$-43.7$} & \\
\midrule
Highways \& Transport Net (25/26) & Ctrl. & 31.9 & 17.1 & 3.0 & $+14.8$ & $+6.02$ & $+25.8$ & $+6.44$ \\
Planning \& Dev.\ Net (25/26) & Ctrl. & 21.2 & 13.2 & 17.4 & $+8.0$ & $+3.27$ & $+4.0$ & $+0.79$ \\
Central Services (3-yr Avg Net) & Ctrl. & 63.8 & 57.2 & 59.9 & $+6.7$ & $+2.72$ & $+10.7$ & $-5.09$ \\
Env.\ \& Waste incl.\ WDA (25/26) & Ctrl. & 101.4 & 113.5 & 116.3 & $-12.1$ & $-4.95$ & $-14.5$ & $-11.19$ \\
Cultural \& Related (25/26) & Ctrl. & 16.4 & 31.3 & 34.9 & $-15.0$ & $-6.11$ & $-18.3$ & $-7.80$ \\
\midrule
\textbf{Total Non-Edu Net (3-yr Avg)} & \textbf{All} & \textbf{991.9} & \textbf{960.0} & \textbf{1,020.4} & \textbf{$+31.9$} & \textbf{$+13.02$} & \textbf{$+39.8^\dagger$} & \textbf{$+36.97^\dagger$} \\
\bottomrule
\end{tabular}
\par\smallskip\raggedright\scriptsize
\emph{Notes:} Population base = 408,087 (Mid-2025 ONS). CIPFA = 8 outer-London Nearest Neighbours; Outer = 19 other Outer London boroughs. Outer-20 shows the residual from equation~\eqref{eq:need_ols} estimated within Outer London ($n=20$); Huber shows the all-London Huber M-estimator ($c=1.345$) implied gap in \pounds{}m/year. $^\dagger$Total row reports Barnet's scale- and need-adjusted OLS residual within Outer London (+\pounds39.8/res = +\pounds16.2m/yr) and across all 32 London boroughs (+\pounds90.6/res = +\pounds36.97m/yr).
\end{table}

% ======================================================================
% APPENDIX D: FISCAL STRESS INDEX, EFS & 32-BOROUGH BENCHMARK
% ======================================================================
\clearpage
\section{Fiscal Stress Index Methodology and Complete Resilience Tables}\label{app:fiscal}

The \textbf{Composite Fiscal Stress Index} (rescaled 0--100, where 100 denotes the highest stress in London) averages five equally weighted $z$-scores across all 32 boroughs: (i) low usable General Fund reserves as \% of Net Revenue Expenditure (NRE) at 31 March 2026; (ii) steep 2021/22--2025/26 real reserve burn; (iii) high Capital Financing Requirement (CFR) to NRE leverage ratio; (iv) high 2025/26--2026/27 MHCLG EFS approvals as \% of NRE; and (v) low 2025/26 in-year Council Tax collection rate (\texttt{QRC4}).

Non-parametric hypothesis tests confirm the balance-sheet bifurcation reported in Section~\ref{sec:bailouts}: usable General Fund reserves as \% of NRE are significantly lower in the 10 recent EFS boroughs than in the 22 non-EFS boroughs (28.1\% vs 57.3\%, one-sided Mann-Whitney $p = 0.00094$), whereas pooled mean efficiency differs insignificantly across all 10 EFS vs 22 non-EFS boroughs (82.5\% vs 84.5\%, $p = 0.35$) because frontier-efficient EFS authorities (Haringey \#2, Hillingdon \#7, Enfield \#10, Newham \#11) offset bottom-two authorities (Barnet \#31, Croydon \#32). Across all 32 boroughs, Spearman rank correlations show no positive link between 2026/27 borough Band D Council Tax and Composite Efficiency ($\rho = -0.163$, $p = 0.372$), nor between 8-year Band D growth and efficiency ($\rho = -0.176$, $p = 0.334$) or service quality ($\rho = +0.206$, $p = 0.257$).

\begin{table}[htbp]
\centering
\caption{London Boroughs Receiving MHCLG Exceptional Financial Support (FY 2020/21 to FY 2026/27)}
\label{tab:app_efs_table}
\scriptsize
\setlength{\tabcolsep}{3pt}
\begin{tabular}{@{}lrrrrrrrrrr@{}}
\toprule
\textbf{Borough} & \textbf{Prior} & \textbf{24/25} & \textbf{25/26} & \textbf{26/27} & \textbf{25--27} & \textbf{S16 Dr.} & \textbf{Res.} & \textbf{CFR/} & \textbf{Str.} & \textbf{Eff.} \\
 & \textbf{(\pounds m)} & \textbf{(\pounds m)} & \textbf{(\pounds m)} & \textbf{(\pounds m)} & \textbf{(\pounds m)} & \textbf{25/26} & \textbf{\% NRE} & \textbf{NRE} & \textbf{Rk} & \textbf{Rk} \\
\midrule
Croydon & 331.0 & 51.0 & 110.3 & 119.0 & 229.3 & 108.7 & 29.3\% & 4.80$\times$ & \#3 & \#32 \\
Havering * & 18.1 & 30.4 & 88.0 & 77.0 & 165.0 & 37.7 & 32.6\% & 3.98$\times$ & \#9 & \#18 \\
Hillingdon * & 0.0 & 0.0 & 88.0 & 62.0 & 150.0 & 83.0 & 35.6\% & 4.27$\times$ & \#8 & \#7 \\
\rowcolor{barnetrow}
\textbf{Barnet} & \textbf{0.0} & \textbf{0.0} & \textbf{55.7} & \textbf{79.6} & \textbf{135.3} & \textbf{46.0} & \textbf{19.9\%} & \textbf{4.41$\times$} & \textbf{\#2} & \textbf{\#31} \\
Haringey & 0.0 & 10.0 & 40.6 & 84.0 & 124.6 & 40.6 & 16.9\% & 5.49$\times$ & \#1 & \#2 \\
Redbridge * & 0.0 & 0.0 & 0.0 & 70.0 & 70.0 & 0.0 & 14.9\% & 2.92$\times$ & \#12 & \#21 \\
Lambeth & 125.0 & 50.0 & 46.0 & 20.0 & 66.0 & 9.0 & 32.5\% & 4.05$\times$ & \#10 & \#19 \\
Newham & 0.0 & 16.0 & 51.2 & 0.0 & 51.2 & 46.1 & 45.6\% & 7.08$\times$ & \#5 & \#11 \\
Waltham Forest & 0.0 & 0.0 & 0.0 & 19.0 & 19.0 & 0.0 & 23.1\% & 2.80$\times$ & \#15 & \#24 \\
Enfield * & 0.0 & 20.0 & 10.0 & 0.0 & 10.0 & 10.0 & 30.6\% & 5.32$\times$ & \#11 & \#10 \\
\midrule
\emph{RBKC (prior only)} & \emph{75.0} & \emph{0.0} & \emph{0.0} & \emph{0.0} & \emph{0.0} & \emph{0.0} & \emph{34.6\%} & \emph{4.00$\times$} & \emph{\#7} & \emph{\#15} \\
\textbf{London Total} & \textbf{549.1} & \textbf{177.4} & \textbf{489.8} & \textbf{530.6} & \textbf{1,020.4} & \textbf{381.1} & \emph{48.2\%} & \emph{3.70$\times$} & & \\
\bottomrule
\end{tabular}
\par\smallskip\raggedright\scriptsize
\emph{Notes:} EFS approvals parsed directly from archived GOV.UK MHCLG Exceptional Financial Support guidance (FY 2020/21--2026/27). S16 Dr.\ 25/26 = actual Section 16(2)(b) capitalisation reported in MHCLG \texttt{RS\_2025-26}. * denotes Barnet CIPFA Nearest Neighbour peer. Bottom row shows column sums for EFS and 32-borough means for Reserves and CFR/NRE.
\end{table}

\begin{table}[htbp]
\centering
\caption{Complete 32-Borough London Fiscal Stress, Reserves, Leverage, and Council Tax Benchmark (1 = Highest Stress)}
\label{tab:app_fiscal_32}
\scriptsize
\setlength{\tabcolsep}{3pt}
\begin{tabular}{@{}rllrrrrrrrr@{}}
\toprule
\textbf{Rk} & \textbf{Borough} & \textbf{Area} & \textbf{Stress} & \textbf{Res.} & \textbf{Burn} & \textbf{CFR/} & \textbf{Band D} & \textbf{8-Yr} & \textbf{CTax} & \textbf{EFS} \\
 & (* = CIPFA Peer) & & \textbf{Idx} & \textbf{\% NRE} & \textbf{21--25} & \textbf{NRE} & \textbf{26/27 (\pounds)} & \textbf{Grwth} & \textbf{Coll.} & \textbf{(\pounds m)} \\
\midrule
1 & Haringey & Outer & 100.0 & 16.9\% & $-57.9\%$ & 5.49$\times$ & 1,803 & $+40.7\%$ & 93.2\% & 124.6 \\
\rowcolor{barnetrow}
\textbf{2} & \textbf{Barnet} & \textbf{Outer} & \textbf{98.0} & \textbf{19.9\%} & \textbf{$-69.8\%$} & \textbf{4.41$\times$} & \textbf{1,622} & \textbf{$+36.4\%$} & \textbf{92.8\%} & \textbf{135.3} \\
3 & Croydon & Outer & 88.9 & 29.3\% & $-35.2\%$ & 4.80$\times$ & 2,089 & $+55.6\%$ & 94.2\% & 229.3 \\
4 & Barking \& Dagenham & Outer & 86.4 & 56.0\% & $-26.6\%$ & 10.04$\times$ & 1,688 & $+40.7\%$ & 92.4\% & 0.0 \\
5 & Newham & Outer & 85.9 & 45.6\% & $-49.9\%$ & 7.08$\times$ & 1,434 & $+48.6\%$ & 92.5\% & 51.2 \\
6 & Brent * & Outer & 85.6 & 38.7\% & $-66.2\%$ & 4.53$\times$ & 1,725 & $+43.5\%$ & 91.6\% & 0.0 \\
7 & Kensington \& Chelsea & Inner & 84.9 & 34.6\% & $-58.6\%$ & 4.00$\times$ & 1,156 & $+36.8\%$ & 91.2\% & 0.0 \\
8 & Hillingdon * & Outer & 81.0 & 35.6\% & $-94.9\%$ & 4.27$\times$ & 1,535 & $+37.9\%$ & 96.5\% & 150.0 \\
9 & Havering * & Outer & 78.9 & 32.6\% & $-33.3\%$ & 3.98$\times$ & 1,914 & $+40.4\%$ & 95.7\% & 165.0 \\
10 & Lambeth & Inner & 78.4 & 32.5\% & $-39.3\%$ & 4.05$\times$ & 1,537 & $+40.7\%$ & 92.4\% & 66.0 \\
11 & Enfield * & Outer & 77.6 & 30.6\% & $-39.9\%$ & 5.32$\times$ & 1,757 & $+39.3\%$ & 92.1\% & 10.0 \\
12 & Redbridge * & Outer & 76.7 & 14.9\% & $-59.9\%$ & 2.92$\times$ & 1,784 & $+42.1\%$ & 96.5\% & 70.0 \\
13 & Tower Hamlets & Inner & 73.8 & 27.9\% & $-48.9\%$ & 1.70$\times$ & 1,327 & $+34.6\%$ & 92.1\% & 0.0 \\
14 & Westminster & Inner & 69.8 & 99.7\% & $-56.7\%$ & 6.61$\times$ & 538 & $+29.1\%$ & 93.3\% & 0.0 \\
15 & Waltham Forest & Outer & 68.5 & 23.1\% & $-45.4\%$ & 2.80$\times$ & 1,876 & $+42.1\%$ & 94.8\% & 19.0 \\
16 & Hackney & Inner & 62.1 & 34.3\% & $-40.9\%$ & 2.32$\times$ & 1,550 & $+43.4\%$ & 93.3\% & 0.0 \\
17 & Islington & Inner & 60.3 & 57.2\% & $-38.0\%$ & 3.57$\times$ & 1,598 & $+40.7\%$ & 92.9\% & 0.0 \\
18 & Hounslow & Outer & 58.9 & 46.4\% & $-48.3\%$ & 3.72$\times$ & 1,675 & $+43.4\%$ & 96.1\% & 0.0 \\
19 & Southwark & Inner & 57.9 & 65.1\% & $-9.2\%$ & 5.73$\times$ & 1,457 & $+40.7\%$ & 94.1\% & 0.0 \\
20 & Camden & Inner & 56.4 & 48.0\% & $-22.3\%$ & 2.51$\times$ & 1,697 & $+42.1\%$ & 93.0\% & 0.0 \\
21 & Greenwich & Inner & 55.8 & 73.2\% & $-26.7\%$ & 4.66$\times$ & 1,597 & $+40.7\%$ & 93.2\% & 0.0 \\
22 & Bexley & Outer & 53.7 & 27.8\% & $-34.3\%$ & 1.49$\times$ & 1,856 & $+43.4\%$ & 94.8\% & 0.0 \\
23 & Harrow * & Outer & 53.0 & 29.1\% & $-12.7\%$ & 2.65$\times$ & 2,001 & $+43.4\%$ & 95.6\% & 0.0 \\
24 & Sutton & Outer & 48.2 & 20.8\% & $-31.0\%$ & 2.95$\times$ & 1,868 & $+42.8\%$ & 97.9\% & 0.0 \\
25 & Lewisham & Inner & 45.8 & 85.0\% & $-12.5\%$ & 2.41$\times$ & 1,727 & $+43.4\%$ & 91.7\% & 0.0 \\
26 & Kingston upon Thames & Outer & 44.1 & 35.4\% & $-30.0\%$ & 3.19$\times$ & 2,099 & $+42.0\%$ & 98.1\% & 0.0 \\
27 & Ealing & Outer & 41.3 & 45.0\% & $-6.6\%$ & 3.34$\times$ & 1,628 & $+42.1\%$ & 95.9\% & 0.0 \\
28 & Hammersmith \& Fulham & Inner & 37.5 & 117.4\% & $+2.8\%$ & 4.83$\times$ & 1,009 & $+38.6\%$ & 92.3\% & 0.0 \\
29 & Bromley * & Outer & 34.2 & 65.7\% & $-31.4\%$ & 0.34$\times$ & 1,630 & $+40.7\%$ & 96.8\% & 0.0 \\
30 & Richmond upon Thames & Outer & 32.6 & 48.1\% & $-16.0\%$ & 1.06$\times$ & 1,976 & $+39.8\%$ & 98.1\% & 0.0 \\
31 & Merton * & Outer & 26.7 & 73.0\% & $-0.6\%$ & 0.65$\times$ & 1,636 & $+39.4\%$ & 95.4\% & 0.0 \\
32 & Wandsworth & Inner & 0.0 & 133.0\% & $+25.0\%$ & 0.80$\times$ & 518 & $+20.8\%$ & 97.0\% & 0.0 \\
\bottomrule
\end{tabular}
\par\smallskip\raggedright\scriptsize
\emph{Notes:} Stress Idx = five-pillar Composite Fiscal Stress Index (0--100; 100 = highest stress). Reserves \% NRE = usable General Fund reserves (unallocated + other earmarked) at 31 March 2026 divided by 2025/26 Net Revenue Expenditure. Burn 21--25 = real percentage change in usable reserves from 31 March 2022 to 31 March 2025 (prior to 2025/26 EFS draws). Band D 26/27 is the borough element excluding GLA precept; 8-Yr Grwth is nominal cumulative percentage change from 2018/19 to 2026/27.
\end{table}

\begin{table}[htbp]
\centering
\caption{Barnet Council Eight-Year Real Financial, Reserves, Interest, and Efficiency Trajectory (Constant 2025/26 GBP)}
\label{tab:app_barnet_traj}
\scriptsize
\begin{tabular}{@{}lrrrrrrrr@{}}
\toprule
\textbf{Financial} & \textbf{NRE} & \textbf{Unalloc.} & \textbf{Usable GF} & \textbf{Reserves} & \textbf{External} & \textbf{BC92 SFA} & \textbf{Annual Rel.} & \textbf{Annual} \\
\textbf{Year} & \textbf{(\pounds m)} & \textbf{GF (\pounds m)} & \textbf{Res. (\pounds m)} & \textbf{\% NRE} & \textbf{Int. (\pounds m)} & \textbf{Eff. (\%)} & \textbf{Eff. (\%)} & \textbf{Rk /32} \\
\midrule
2018/19 & 343.0 & 0.0 & 81.5 & 23.8\% & 6.57 & 72.89 & 66.80 & 30 \\
2019/20 & 336.2 & 19.3 & 93.0 & 27.7\% & 7.83 & 73.28 & 72.19 & 26 \\
2020/21 & 293.5 & 18.3 & 190.6 & 65.0\% & 7.69 & 73.67 & 73.08 & 25 \\
2021/22 & 300.6 & 29.9 & 213.9 & 71.2\% & 8.63 & 74.05 & 68.04 & 31 \\
2022/23 & 306.2 & 27.9 & 158.4 & 51.7\% & 9.53 & 74.43 & 68.36 & 31 \\
2023/24 & 371.7 & 16.2 & 93.5 & 25.2\% & 12.51 & 74.80 & 67.56 & 32 \\
2024/25 & 354.3 & 15.6 & 64.6 & 18.2\% & 43.63 & 75.17 & 72.86 & 26 \\
2025/26 & 328.3 & 15.1 & 65.3 & 19.9\% & 45.90 & 75.54 & 76.46 & 23 \\
\bottomrule
\end{tabular}
\par\smallskip\raggedright\scriptsize
\emph{Notes:} All monetary columns deflated to constant 2025/26 GBP via HM Treasury GDP deflators (Oct 2026). In FY 2018/19 Barnet reported its General Fund balance inside earmarked reserves on MHCLG \texttt{RS}; FY 2025/26 reserves of \pounds65.3m reflect \pounds45.95m in drawn Section 16(2)(b) capitalisation. BC92 SFA Eff.\ reports the \citet{BatteseCoelli1992} time-varying efficiency trajectory ($\hat{\eta}=+0.017$, $p=0.396$); Annual Rel.\ Eff.\ reports year-by-year relative efficiency vs the annual London frontier (noting FY 2025/26 reflects the \pounds23.0m single-year Central Services recharge documented in Appendix~\ref{app:data}).
\end{table}

% ======================================================================
% APPENDIX E: FORENSIC PROCUREMENT SCREENING & SUPPLIER TABLES
% ======================================================================
\clearpage
\section{Barnet Forensic Procurement Screening and Supplier Reference Tables}\label{app:forensic}

For Barnet's 954,773 clean transaction records (2,949 unique canonical suppliers in 2023/24, 2,748 in 2024/25, 2,659 in 2025/26, and 2,344 in April--November 2026), we compute supplier concentration using Top-20 shares and the Herfindahl-Hirschman Index ($\text{HHI} = \sum s_j^2$ on a 0--10,000 scale). Across all payees including subsidiaries, Top-20 share / HHI declined from 60.0\% / 663 (2023/24) and 58.9\% / 661 (2024/25) to 54.1\% / 552 (2025/26) and 47.8\% / 295 (2026/27 YTD). Separating strictly external commercial vendors yields low-to-moderate concentration: 37.5\% / 150 (2023/24), 36.6\% / 139 (2024/25), 32.9\% / 114 (2025/26, exact $\text{HHI} = 113.7$), and 34.0\% / 114 (2026/27 YTD).

Table~\ref{tab:app_procurement_screen} documents two descriptive audit screens across all $n=425{,}263$ positive external commercial invoices ($\ge \text{\pounds}100$) in the three complete financial years FY 2023/24--2025/26:
\begin{enumerate}
    \item \textbf{Slope-Adjusted Threshold Bunching:} Compares invoice counts in symmetric $\pm 5\%$ windows ($[0.95T, T)$ vs $(T, 1.05T]$, excluding exact round-number invoices at $T$) around five procurement thresholds (\pounds5k, \pounds10k, \pounds25k, \pounds50k, \pounds100k), dividing the observed ratio by the local Pareto slope in immediately adjacent control bands $[0.85T, 0.90T) / [0.90T, 0.95T)$. No excess clustering occurs at \pounds5k ($0.702$), \pounds25k ($1.008$), or \pounds100k ($0.639$); modest sub-threshold elevation appears at \pounds10k ($1.277$, $p<0.0001$) and \pounds50k ($1.142$, $p=0.0077$).
    \item \textbf{Benford's Law First-Digit Test:} Following \citet{Nigrini2012}, the first-digit Mean Absolute Deviation across $n=425{,}263$ external commercial invoices $\ge \text{\pounds}100$ is $\text{MAD} = 0.02013$. Leading digits 1, 2, and 3 appear at 31.7\%, 21.2\%, and 16.4\% versus theoretical frequencies of 30.1\%, 17.6\%, and 12.5\% ($+1.63$, $+3.56$, and $+3.87$ percentage points respectively), a textbook signature of fixed weekly domiciliary care tariffs, recurring homecare packages, and standardised agency day-rates rather than irregular invoicing.
\end{enumerate}

Tables~\ref{tab:app_top_vendors}, \ref{tab:app_consultancy}, and~\ref{tab:app_directorate} provide the full external vendor rankings, three-year strict consultancy breakdown, directorate expenditure distribution, and official senior pay headcount trajectory.

\begin{table}[htbp]
\centering
\caption{Descriptive Procurement Screening Diagnostics on Barnet External Commercial Invoices (FY 2023/24--2025/26)}
\label{tab:app_procurement_screen}
\scriptsize
\setlength{\tabcolsep}{3.5pt}
\begin{tabular}{@{}rrrrrrr@{}}
\toprule
\textbf{Threshold $T$} & \textbf{Below Band} & \textbf{Above Band} & \textbf{Exact $T$} & \textbf{Below/Above} & \textbf{Control Slope} & \textbf{Excess Bunching} \\
\textbf{(\pounds)} & \textbf{$[0.95T, T)$} & \textbf{$(T, 1.05T]$} & \textbf{Count} & \textbf{Ratio} & \textbf{$[0.85,0.90]/[0.90,0.95]$} & \textbf{Factor (Binom.\ $p$)} \\
\midrule
5,000 & 3,508 & 3,216 & 307 & 1.091 & 1.553 & 0.702 ($p=0.0004$) \\
10,000 & 1,264 & 961 & 91 & 1.315 & 1.030 & 1.277 ($p<0.0001$) \\
25,000 & 352 & 334 & 64 & 1.054 & 1.045 & 1.008 ($p=0.5163$) \\
50,000 & 166 & 120 & 18 & 1.383 & 1.211 & 1.142 ($p=0.0077$) \\
100,000 & 56 & 49 & 15 & 1.143 & 1.787 & 0.639 ($p=0.5584$) \\
\bottomrule
\end{tabular}
\par\smallskip\raggedright\scriptsize
\emph{Notes:} Sample covers strictly external commercial positive invoices (FY 2023/24--2025/26). Excess bunching factor divides the observed below-to-above ratio (excluding exact round-number invoices at $T$) by the local Pareto slope ratio immediately below the window. Benford's Law first-digit test across $n=425{,}263$ commercial invoices $\ge \text{\pounds}100$ yields $\text{MAD}=0.02013$ (digits 1, 2, 3 exceed theoretical frequencies by $+1.63$, $+3.56$, and $+3.87$ pp respectively, consistent with structured care and agency rate cards).
\end{table}

\begin{table}[htbp]
\centering
\caption{Barnet Council Top 15 Strictly External Commercial Vendors (FY 2025/26 Clean Accounts-Payable Ledger)}
\label{tab:app_top_vendors}
\scriptsize
\setlength{\tabcolsep}{3.5pt}
\begin{tabular}{@{}rlrrll@{}}
\toprule
\textbf{Rk} & \textbf{Canonical Vendor Name} & \textbf{FY 25/26 (\pounds m)} & \textbf{Tx} & \textbf{Primary Directorate} & \textbf{Primary Spend Category} \\
\midrule
1 & Capita Business Services Ltd & 26.27 & 115 & Strategy \& Innovation & ICT Maintenance \& Support \\
2 & Tarmac Kier Joint Venture & 19.32 & 4,429 & Environment & Highways / Works Materials \\
3 & Matrix SCM Ltd & 19.28 & 17,099 & Environment / Multi & Agency Staff (Managed Service) \\
4 & McLaughlin \& Harvey Ltd & 8.30 & 13 & LBB Capital & Capital Outlay \\
5 & Marlborough Highways Ltd & 6.90 & 76 & LBB Capital & Capital Outlay \\
6 & NSL Ltd & 5.78 & 13 & Environment & Street \& Traffic Management \\
7 & Jewish Care & 5.66 & 1,244 & Adults \& Health & Social Care Placements \\
8 & Barnet Lighting Services Ltd & 5.64 & 12 & Environment & Highway Services (PFI) \\
9 & Dimensions UK & 5.56 & 527 & Adults \& Health & Social Care Placements \\
10 & Affinity Water Ltd & 5.49 & 11 & HRA & Water \& Sewerage \\
11 & Change Grow Live Services Ltd & 5.41 & 22 & Adults \& Health & Community Care Services \\
12 & Midco Care Ltd & 3.27 & 343 & Adults \& Health & Social Care Placements \\
13 & Arthur J Gallagher & 3.15 & 12 & Strategy \& Resources & Insurance / Prof.\ Services \\
14 & Thames Homecare Services Ltd & 3.09 & 11,308 & Adults \& Health & Domiciliary Care \\
15 & Nwando Care Ltd & 2.89 & 4,279 & Adults \& Health & Domiciliary Care \\
\bottomrule
\end{tabular}
\par\smallskip\raggedright\scriptsize
\emph{Notes:} Excludes wholly-owned Barnet subsidiaries (The Barnet Group \pounds189.21m, BELS \pounds26.02m, TBG Mosaic \pounds13.85m, Open Door Homes \pounds8.95m), public/statutory pass-throughs (GLA, NLWA, HMRC, schools), and GDPR-redacted individual direct payments (\pounds44.81m). Total FY 2025/26 external commercial spend = \pounds421.58m; Top-15 share = 29.9\%.
\end{table}

\begin{table}[htbp]
\centering
\caption{Barnet Top 12 Strict External Consultancy and Audit Recipients (3-Year Complete Ledger, FY 2023/24--2025/26)}
\label{tab:app_consultancy}
\scriptsize
\begin{tabular}{@{}rlrrl@{}}
\toprule
\textbf{Rk} & \textbf{Supplier / Advisory Firm} & \textbf{3-Yr Spend (\pounds m)} & \textbf{Tx} & \textbf{Primary Ledger Classification} \\
\midrule
1 & WSP UK Ltd & 1.67 & 190 & Consultancy Fees \\
2 & Grant Thornton UK LLP & 1.20 & 15 & External Audit Fees \\
3 & Liberata UK Ltd & 1.18 & 27 & Consultancy Fees \\
4 & Peopletoo Ltd & 0.92 & 10 & Consultancy Fees (Transformation) \\
5 & PricewaterhouseCoopers LLP & 0.62 & 41 & Audit / Advisory Fees \\
6 & Jacobs UK Ltd & 0.49 & 44 & Capital Outlay (Engineering) \\
7 & Redacted Individual Consultants & 0.34 & 100 & Consultancy Fees \\
8 & Ove Arup \& Partners Ltd & 0.27 & 5 & Consultants Fees \\
9 & Turner \& Townsend Infrastructure Ltd & 0.25 & 4 & Capital Outlay (Programme Mgmt) \\
10 & Concerto Support Services Ltd & 0.23 & 25 & Consultancy Fees \\
11 & CBRE Indirect Investment Services Ltd & 0.22 & 15 & Consultancy Fees \\
12 & We Made That LLP & 0.20 & 8 & Consultancy Fees \\
\bottomrule
\end{tabular}
\par\smallskip\raggedright\scriptsize
\emph{Notes:} Covers strictly coded consultancy and external-audit payments (\pounds12.42m cumulative across FY 2023/24--2025/26: \pounds3.13m, \pounds3.77m, and \pounds5.52m respectively), excluding care-home management fees and general professional services (\pounds55.13m across 3 years).
\end{table}

\begin{table}[htbp]
\centering
\caption{Barnet Directorate Ledger Spend, Agency, and Consultancy Breakdown (FY 2025/26) and Official Senior Pay Trend}
\label{tab:app_directorate}
\scriptsize
\setlength{\tabcolsep}{2.8pt}
\begin{minipage}[t]{0.59\textwidth}
\centering
\textbf{Panel A: Directorate Ledger Breakdown (FY 2025/26)}\\[0.3em]
\begin{tabular}{@{}lrrrr@{}}
\toprule
\textbf{Directorate} & \textbf{Net (\pounds m)} & \textbf{Tx} & \textbf{Agcy} & \textbf{Cons.} \\
\midrule
Adults \& Health & 230.38 & 164,721 & 2.43 & 0.12 \\
LBB Capital & 132.68 & 3,232 & 0.22 & 0.63 \\
Childrens Serv.\ DSG & 129.49 & 13,632 & 0.00 & 0.00 \\
Growth & 95.13 & 4,259 & 1.90 & 0.90 \\
Childrens Family & 87.35 & 81,287 & 6.28 & 0.09 \\
HRA & 49.90 & 254 & 0.00 & 0.07 \\
Collection Fund & 47.14 & 19 & 0.00 & 0.00 \\
Environment & 37.59 & 13,594 & 5.29 & 0.62 \\
Strategy \& Innov. & 28.37 & 1,026 & 0.24 & 1.57 \\
Strategy \& Res. & 26.25 & 1,347 & 1.16 & 1.23 \\
Assurance & 8.45 & 872 & 0.35 & 0.29 \\
Control / Bal.\ Sheet & 4.77 & 2,279 & 1.33 & 0.00 \\
School DM (adj.) & $-8.78$ & 26 & 0.00 & 0.00 \\
\midrule
\textbf{Total Net Ledger} & \textbf{868.71} & \textbf{286,548} & \textbf{19.21} & \textbf{5.52} \\
\bottomrule
\end{tabular}
\end{minipage}\hfill
\begin{minipage}[t]{0.38\textwidth}
\centering
\textbf{Panel B: Senior Pay Headcount}\\[0.3em]
\begin{tabular}{@{}lrrr@{}}
\toprule
\textbf{Disclosure} & \textbf{\pounds50k+} & \textbf{\pounds100k+} & \textbf{\pounds150k+} \\
\midrule
2018/19 & 93 & 15 & 2 \\
2019/20 Q2 & 197 & 16 & 5 \\
2022/23 & 399 & 25 & 5 \\
Feb 2025 & 567 & 35 & 5 \\
\textbf{Mar 2026} & \textbf{726} & \textbf{62} & \textbf{8} \\
\midrule
\multicolumn{4}{@{}l}{\emph{Memo (CMT Pay, Mar 2026):}} \\
\multicolumn{4}{@{}l}{8 CMT posts: \pounds1.39m FTE base} \\
\multicolumn{4}{@{}l}{Chief Exec.: \pounds217,894 (+8.2\%} \\
\multicolumn{4}{@{}l}{vs \pounds201,456 in Feb 2025)} \\
\bottomrule
\end{tabular}
\end{minipage}
\par\smallskip\raggedright\scriptsize
\emph{Notes:} Panel A summarises all 286,548 clean FY 2025/26 monthly CSV ledger transactions by canonical directorate (Agency and Consultancy in \pounds{}m). Panel B compiles Barnet's official Transparency Code Senior Staff Salaries releases (2018/19 through March 2026).
\end{table}

\clearpage
\phantomsection

\end{document}